\documentclass[%
reprint,
twocolumn,
superscriptaddress,
 amsmath,amssymb,
prb,
floatfix,
]{revtex4-2}
\usepackage{hyperref}
\usepackage{color,soul}

\definecolor{darkgreen}{rgb}{0.0,0.35,0.0}

\usepackage[utf8]{inputenc}

\usepackage{natbib}
\usepackage{graphicx}
\usepackage{makecell}

\usepackage{xr}
\makeatletter
\newcommand*{\addFileDependency}[1]{%
\typeout{(#1)}
\@addtofilelist{#1}
\IfFileExists{#1}{}{\typeout{No file #1.}}
}\makeatother

\newcommand*{\myexternaldocument}[1]{%
\externaldocument{#1}%
\addFileDependency{#1.tex}%
\addFileDependency{#1.aux}%
}
\myexternaldocument{SM-fs}
\begin{document}

\title{
%Structure Factor of Supercooled Water Nanodroplets: Size and Temperature Dependence
%\\
Estimating the equation of state of supercooled liquid water from the scattering intensity of nanodroplets
% \\
%Can static scattering  measurements of nanodroplets provide information on the equation of state of supercooled liquid water ?
% Proxies for the equation of state of supercooled liquid water near the liquid-liquid critical point from the structure factor of nanodroplets
% \\
% Structural proxies for the equation of state of supercooled liquid water near the liquid-liquid critical point 
% \\
% Nanodroplet structure-factor proxies for the equation of state of supercooled liquid water near the liquid-liquid critical point
%\\
%Finding the liquid-liquid critical point in supercooled water using the structor factor of nanodroplets
}

\author{Shahrazad M.~A.~Malek}
\affiliation{
 Department of Physics, University of the Fraser Valley, Abbotsford, British Columbia V2S\,7M7, Canada
}

% \author{Francesco Sciortino}
% \affiliation{
%  Dipartimento di Fisica, Sapienza University of Rome, 00185 Rome, Italy
% }

\author{Ahmad M. Almudallal}
\affiliation{
 Department of Physics and Physical Oceanography, Memorial University of Newfoundland, St.~John's, Newfoundland and Labrador A1B\,3X7, Canada
}

\author{Francesco Sciortino}
\affiliation{
Dipartimento di Fisica, Sapienza Universit\`a di Roma, P.le Aldo Moro 5, 00185 Rome, Italy
}

\author{Peter H.~Poole}
\affiliation{
 Department of Physics, St.~Francis Xavier University, Antigonish, Nova Scotia B2G\,2W5, Canada
}

\author{Ivan Saika-Voivod}
\affiliation{
 Department of Physics and Physical Oceanography, Memorial University of Newfoundland, St.~John's, Newfoundland and Labrador A1B\,3X7, Canada
}

\begin{abstract}
Scattering measurements provide direct access to the structure of supercooled water, but relating reciprocal-space observables to the thermodynamic properties of nanodroplets is challenging.
Here, we analyze molecular dynamics simulations of TIP4P/2005 water nanodroplets containing $N=100$ to 2880 molecules over the temperature range $T=180$ to $300$~K and test if we can reconstruct the equation of state (EOS) from either the oxygen-oxygen structure factor $S_{\rm OO}(q)$ or the total scattered intensity, $I(q)$.
The position of the first minimum of either $S_{\rm OO}(q)$ or $I(q)$ can be used to determine an effective droplet radius, $R_1$, and corresponding uniform density, $\rho_1$. 
%Despite the spatially inhomogeneous density distribution of the droplets at low $T$, $\rho_1$ recovers water's density-maximum anomaly, but is systematically larger than the core densities obtained from real-space density profiles. 
The variation of $\rho_1$ with $T$ exhibits water's density-maximum anomaly, although $\rho_1$ is systematically larger than the core densities obtained from real-space droplet density profiles, which develop significant gradients at low $T$.
Using $R_1$ in the curvature-corrected Young-Laplace relation yields internal droplet pressures that, 
when plotted against the core density, yield an EOS that agrees
quantitatively with the EOS obtained 
previously using pressure-tensor calculations.
We further show that the position of the first sharp diffraction peak is a proxy for density that 
can be used to reconstruct
essential features of the EOS without the requirement of knowing $N$.
Both approaches recover the low-density-liquid to high-density-liquid transition observed in water nanodroplets modeled with the WAIL potential at 210~K.
These results demonstrate that the small- and wide-angle 
regions of $I(q)$ together provide 
experimentally accessible structural information from which the thermodynamic behavior of supercooled water nanodroplets can be inferred.
\end{abstract}

\date{\today}

\maketitle

\section{Introduction}

Liquid water exhibits a set of thermodynamic and structural anomalies that become increasingly pronounced upon supercooling. The density maximum, the growth of response functions, and the rapid increase of local tetrahedral order distinguish water from simple liquids and have motivated several thermodynamic scenarios for its metastable phase behavior~\cite{SpeedyAngell1976,Poole1992,MishimaStanley1998,Debenedetti2003,Gallo2016,Handle2017}. 
% \red{[PICK ONE]}
% \blue{Among these, the liquid-liquid phase transition (LLPT) hypothesis proposes that deeply supercooled water separates into low-density liquid (LDL) and high-density liquid (HDL) phases, with the coexistence line ending at a liquid-liquid critical point (LLCP)~\cite{Poole1992,MishimaStanley1998}.}
% \red{[OR]}
Among these, the liquid-liquid critical point (LLCP) hypothesis proposes that a first-order liquid-liquid phase transition (LLPT) line separating a low-density liquid (LDL) and high-density liquid (HDL) terminates at a critical point in the deeply supercooled regime at elevated pressure $P$~\cite{Poole1992,MishimaStanley1998}.
Direct experimental characterization of this regime remains difficult because bulk water crystallizes rapidly below the homogeneous nucleation temperature $T_H$, leaving the region where the LLCP is expected largely  hidden from conventional equilibrium measurements~\cite{Debenedetti2003,Gallo2016,Handle2017}.
% \red{[MENTION] Previous notable experiments of Loerting, Wyslouzil, and Nilsson~\cite{Kim_Science_2020,Nilsson_NatComm_2023,NilssonScience2026} and interpretation~\cite{kumar_rethinking_2026,nilsson_comment_2026,molinero_response_2026} }
Microdroplets and nanodroplets 
have been %are 
used in experiments to probe the properties of liquid water as temperature $T$ decreases below $T_H$~\cite{Manka2012,bhabhe_freezing_2013,Sellberg2014,Amaya2018}. The existence of the LLPT can also be inferred from first-order-like transitions in glassy water~\cite{winkel_equilibrated_2011,Handle2017,Bachler2019}.  Perhaps the most compelling experimental evidence for the LLPT comes from the heating of tiny glassy samples and the characterization of structural changes in the short-lived liquid occurring on the sub-microsecond timescale~\cite{Kim_Science_2020,Nilsson_NatComm_2023,NilssonScience2026}.  
% However, despite {\color{red} PERHAPS "due to" instead  of "despite?} the sophistication of such experiments, the  interpretation of results continues as a matter of discussion~\cite{kumar_rethinking_2026,nilsson_comment_2026,molinero_response_2026}.
However, owing to the sophistication of such experiments, the interpretation of results continues as a matter of discussion~\cite{kumar_rethinking_2026,nilsson_comment_2026,molinero_response_2026}.
%
%\red{Nevertheless, experimental advances have provided access to this difficult regime through complementary approaches. Studies of amorphous ices and their transformations by Loerting \textit{et al.} have provided experimental insight into water polyamorphism and its possible connection to liquid-liquid behavior~\cite{Handle2017,Bachler2019}. Wyslouzil \textit{et al.} have studied deeply supercooled water nanodroplets and homogeneous ice nucleation at temperatures extending into no-man's land~\cite{Manka2012,Amaya2018}, while Nilsson \textit{et al.} used ultrafast X-ray scattering from rapidly evaporatively cooled water droplets to probe the liquid structure below the homogeneous nucleation temperature~\cite{Sellberg2014}.}

Scattering experiments provide one of the most direct experimental routes for probing the structure of supercooled water. X-ray and neutron scattering measurements have established that cooling water enhances tetrahedral local structure and changes the oxygen-oxygen correlations that dominate the principal features of the structure factor \cite{Soper2000,Skinner2013,AmannWinkel2016}. Ultrafast x-ray scattering
experiments on evaporatively cooled micron-sized droplets have extended measurements of metastable liquid water below the bulk homogeneous nucleation limit, reaching approximately 227~K before crystallization occurs \cite{Sellberg2014}. Subsequent wide-angle x-ray scattering (WAXS) measurements determined the oxygen–oxygen structure factor of supercooled water down to 228.5~K and revealed anomalous temperature dependence of its principal diffraction peaks, including a pronounced increase in the first diffraction peak and an anomalous shift of its position that was interpreted as evidence for enhanced tetrahedral ordering and reduced local density upon deep supercooling~\cite{Esmaeildoost2021}. Small-angle x-ray scattering (SAXS) experiments have also shown enhanced density fluctuations in supercooled water, connecting reciprocal-space observables to the growth of thermodynamic response functions \cite{Huang2010,Pathak2021}. 
%[[[These studies make the \blue{dependence of scattering on the wavenumber $q$ particularly valuable.} It is directly accessible experimentally and is sensitive to both local structure and long-wavelength density fluctuations.]]]

% \blue{
% In simulations of water it is natural to focus on the oxygen-oxygen structure factor $S_{\rm OO}(q)$ because it only depends on atomic coordinates. In experiments, the scattering intensity $I(q)$ is more directly accessible.  In this paper, we initially focus on $S_{\rm OO}(q)$.  We reanalyze our results in terms of $I(q)$ and find the two approaches equivalent. We treat $I(q)$ as having background scattering effects removed, i.e., as being equal to the scattering cross-section.  
% }

In simulations of water it is convenient to focus on the oxygen-oxygen structure factor $S_{\rm OO}(q)$ as a function of the wavenumber $q$ because it only depends on the oxygen atomic coordinates. In experiments, it is the total scattering intensity $I(q)$ that is measured, which depends on both the atomic coordinates and the (radiation probe dependent) atomic form factors.  In this paper, we initially focus on $S_{\rm OO}(q)$.  We then reanalyze our results in terms of $I(q)$ and find the two approaches equally informative. 
%[[[In the present work, we treat $I(q)$ as having background scattering effects removed, i.e., as being equal to the scattering cross-section.]]]  

Computer simulations complement experiments by providing molecular configurations from which both real-space and reciprocal-space observables can be computed. In addition to $S_{\rm OO}(q)$, simulations provide direct access to quantities that are not readily measurable experimentally, such as local density, microscopic pressure tensors, and spatially resolved structural order parameters. By comparing these microscopic quantities with the corresponding $S_{\rm OO}(q)$, simulations establish how changes in experimentally observable scattering features reflect changes in the underlying liquid structure, including density, tetrahedral ordering, and the relative populations of LDL-like and HDL-like environments \cite{Soper2000,Skinner2013,AmannWinkel2016,Esmaeildoost2021}. Such relationships are essential for interpreting scattering measurements of deeply supercooled water and for identifying experimentally accessible signatures of its anomalous thermodynamic behavior.

Water nanodroplets offer an intriguing route to probe the deeply supercooled regime. Their small volume suppresses crystallization relative to bulk samples, while their large surface-to-volume ratio allows cooling to deeply supercooled temperatures~\cite{Sellberg2014,Laksmono2015}. In addition, the curvature of a liquid droplet of radius $R$ and surface tension $\gamma$ produces a Laplace pressure, $P_L \simeq 2\gamma/R$, that increases as the droplet radius decreases. For nanodroplets, $P_L$ can reach tens to hundreds of megapascals, placing the droplet interior in a region of the phase diagram of water relevant to the proposed
%liquid-liquid criticality
LLCP~\cite{Malek2018NC,Malek2018JPCM,Malek2019JCP,sciortino2024natphys}. Nucleation studies employing nanodroplets with $R<10$~nm already incorporate an internal droplet $P$ of up to 50~MPa in modeling the results~\cite{Amaya2018}. Previous simulations of TIP4P/2005 water nanodroplets showed that
thermodynamic and structural anomalies persist in droplets containing
only a few hundred molecules, and that the Laplace pressure of the
smallest droplets can approach the critical point of the model located at
%$T_c=182$~K and $P_c=170$~MPa according to earlier estimates~\cite{gonzalez2016}, and at 
$T_c=173$~K and $P_c=186$~MPa from recent estimates~\cite{debenedetti2020, sciortino2024}. At low temperature, the interiors of larger nanodroplets, for which $P < P_c$, develop significant radial density gradients as the conditions of the bulk LLPT are approached
\cite{Malek2018NC,Malek2018JPCM}: While the core density approaches the low density appropriate for the interior $P$, the subsurface maintains a high density. More recent simulations using the
WAIL water model~\cite{pinnick2012}, for which the LLCP occurs 
%at 
in the range $T_c=205$ to $210$~K and $P_c = 50$~MPa according to early estimates~\cite{Li2013} and at $T_c = 210.5$~K and $P_c=36.5$~MPa more recently~\cite{weiss2022}, demonstrated that a fully developed LLPT can occur in
supercooled nanodroplets. At $T=210$~K,
the transition occurs at a critical droplet size of $N_c \approx 15\,000$ molecules~\cite{Malek2025PRL}. While the WAIL nanodroplets also feature high-density subsurfaces, $N_c$ is large enough to accommodate the density gradient close to the interface so that it does not interfere with the observation of the LLPT.

% despite the density gradient, we can still ee the trend of LLPT

A central challenge, however, is that the most direct simulation diagnostics of nanodroplet anomalies are not always experimentally convenient. In earlier work, the identification of anomalous behavior relied on quantities such as the core density, radial density profiles, the Laplace pressure, and local structural measures extracted directly from molecular trajectories \cite{Malek2018NC,Malek2018JPCM,Malek2019JCP,Malek2025PRL}. These observables are useful in simulations, but obtaining them experimentally may require model-dependent reconstruction of the droplet density profile or indirect inference of the internal pressure. By contrast, $S_{\rm OO}(q)$ is a standard scattering observable. If the same anomalies previously detected through trajectory-based quantities are encoded in the structure factor, then nanodroplet scattering could provide experimental signatures of supercooled-water anomalies and, potentially, of the LLPT itself.  
In terms of the density gradients, the TIP4P/2005 model represents a worst-case scenario: the small $N_c$ implies that density gradients have a large impact on nanodroplet properties.  If a connection between $S_{\rm OO}(q)$ and thermodynamic anomalies can be established in the case of TIP4P/2005, then it is likely that those connections can be made for models with smaller values of $P_c$ and perhaps also for real water.
In contrast, the WAIL model presents an optimistic case, where $N_c$ is likely larger than what might be expected for real water. Therefore, showing that using $S_{\rm OO}(q)$ alone is sufficient to reveal the LLPT when employing the WAIL model is a necessary condition for revealing the LLPT in real water nanodroplets.

In this work we reanalyze previously generated simulations of supercooled TIP4P/2005 and WAIL water nanodroplets to determine how the anomalous thermodynamic behavior of the droplets is reflected in the oxygen-oxygen structure factor. We focus on the temperature and droplet size dependence of $S_{\rm OO}(q)$. In particular, we use the position of its first minimum in the SAXS regime, and use the first sharp diffraction peak (FSDP) in the WAXS regime. We show that the first minimum can be used to define an effective droplet radius and density, and that this effective density reproduces the density anomalies previously obtained from real-space droplet profiles. We then use this radius to %construct 
compute
an effective Laplace pressure and use the $q$ value of the
FSDP as another proxy for density. We  
compare the resulting equation-of-state-like functions with earlier trajectory-based calculations of the equation of state (EOS). The purpose is not to replace the microscopic information available in simulations, but to identify which parts of that information are accessible through a scattering observable. Establishing this connection is a step toward using nanodroplet $S_{\rm OO}(q)$ measurements to detect the anomalies of deeply supercooled water under conditions where direct bulk experiments remain limited by rapid crystallization.
In the following, we develop the methodology for TIP4P/2005, where the nanodroplets are smaller and for which we have data at different $T$, and then confirm the methodology for WAIL.
In Appendix~\ref{app:scattering-intensity}, we detail the calculation of $I(q)$ from partial structure factors and relevant x-ray atomic form factors.  Appendix~\ref{app:Iqresults} presents all the results obtained using $I(q)$, showing them to be equivalent to those obtained from $S_{\rm OO}(q)$.

\section{Computational Methods}

\subsection{Simulation Details}

The present analysis is based on the molecular dynamics trajectories of supercooled TIP4P/2005 water nanodroplets reported previously in Ref.~\cite{Malek2018NC}. A representative subset of the same equilibrated configurations is reanalyzed here to investigate the structural information contained in  $S_{\rm OO}(q)$, and its relationship to the thermodynamic properties of the droplets.

The droplets contain from $N=100$ to 2880 water molecules, with $T$ ranging from $180$~K to $300$~K. All simulations were performed in the canonical ($NVT$) ensemble using the TIP4P/2005 water model~\cite{AbascalVega2005} and the GROMACS molecular dynamics package (version 4.6.1)~\cite{Berendsen1995,Lindahl2001,vanDerSpoel2005,Hess2008}. Periodic cubic simulation boxes sufficiently large to eliminate direct interactions between a droplet and its periodic images were employed, with a cutoff equal to one-half of the box length so that all intermolecular interactions within the droplet were included without truncation. Temperature was controlled using the Nos\'e-Hoover thermostat with a time constant of 0.1~ps, and the equations of motion were integrated using the leapfrog algorithm with a time step of 2~fs. Complete simulation details, equilibration procedures, and trajectory generation are given in Ref.~\cite{Malek2018NC}.
Similar simulations of WAIL nanodroplets, with $N$ ranging from 1000 to $80\,000$, are described in Ref.~\cite{Malek2025PRL} and focus on a single temperature of $T=210$~K.

Additionally, we carry out standard simulations in the canonical ensemble of bulk TIP4P/2005 with 360 molecules to provide a reference context for some of the nanodroplet results. 

\subsection{Structure Factor}
% {\color{red} I would rather use $I(q)$, since most of the experimentalists learn that $I(q)=P(q)S(q)$}
The structure factor provides a measure of density-density correlations in reciprocal space. 
%In the present work, the quantity calculated is the oxygen-oxygen partial structure factor, given by,
We calculate and employ for our analysis the oxygen-oxygen partial structure factor, which is given by,
\begin{align}
S_{\rm OO}(q)
&=
\frac{1}{N}
\left<
\sum_{i=1}^{N}
\sum_{j=1}^{N}
\exp
\left[
-i\mathbf q\cdot
\left(
\mathbf r_i^{\mathrm O}-\mathbf r_j^{\mathrm O}
\right)
\right]
\right>,
\label{eq:Sq_OO}
\end{align}
where $\mathbf r_i^{\rm O}$ is the position vector of oxygen atom $i$, $q=|\mathbf q|$ is the magnitude of the scattering vector $\mathbf q$ and $\langle\cdots\rangle$ denotes an average over sampled configurations and over reciprocal-space vectors having the same magnitude.  We are able to estimate uncertainties in quantities derived from $S_{\rm OO}(q)$ in two ways. (i) We first average the quantity within $\langle\cdots\rangle$ in Eq.~(\ref{eq:Sq_OO}) over $q$-vectors only, calculate the quantity of interest for each configuration, and then average over configurations.  (ii) We calculate the quantity of interest from the configurationally-averaged $S_{\rm OO}(q)$ by fitting a curve to the data (e.g., to find a minimum or maximum)
and determine uncertainties from uncertainties in fit parameters.

\section{Results}

\subsection{TIP4P/2005}

\subsubsection{Density from the first minimum in $S_{\rm OO}(q)$}

\begin{figure}[!t]
\centering
\includegraphics[width=0.9\columnwidth]{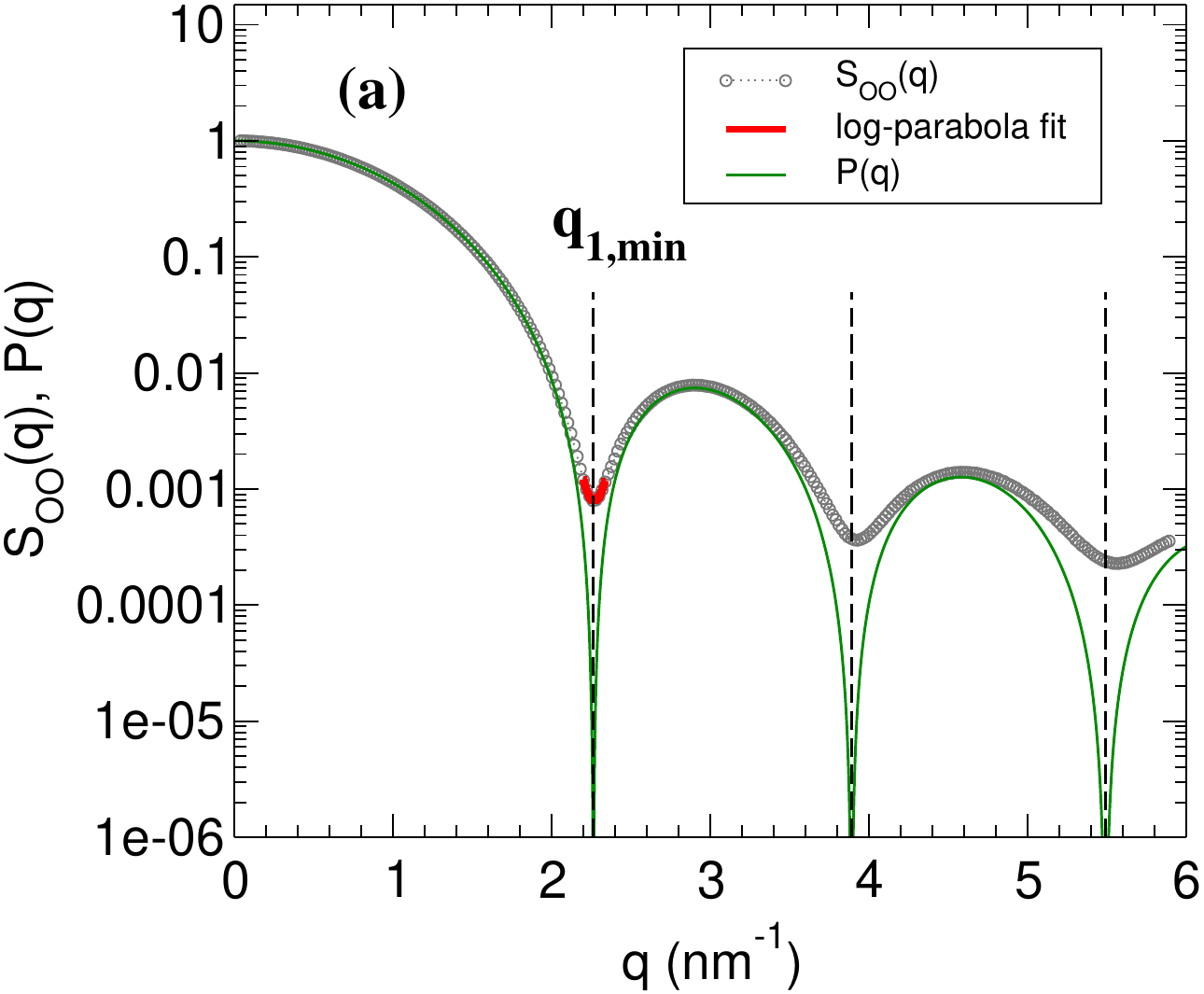}

\hspace*{0.035\columnwidth}%
\includegraphics[width=0.9\columnwidth]{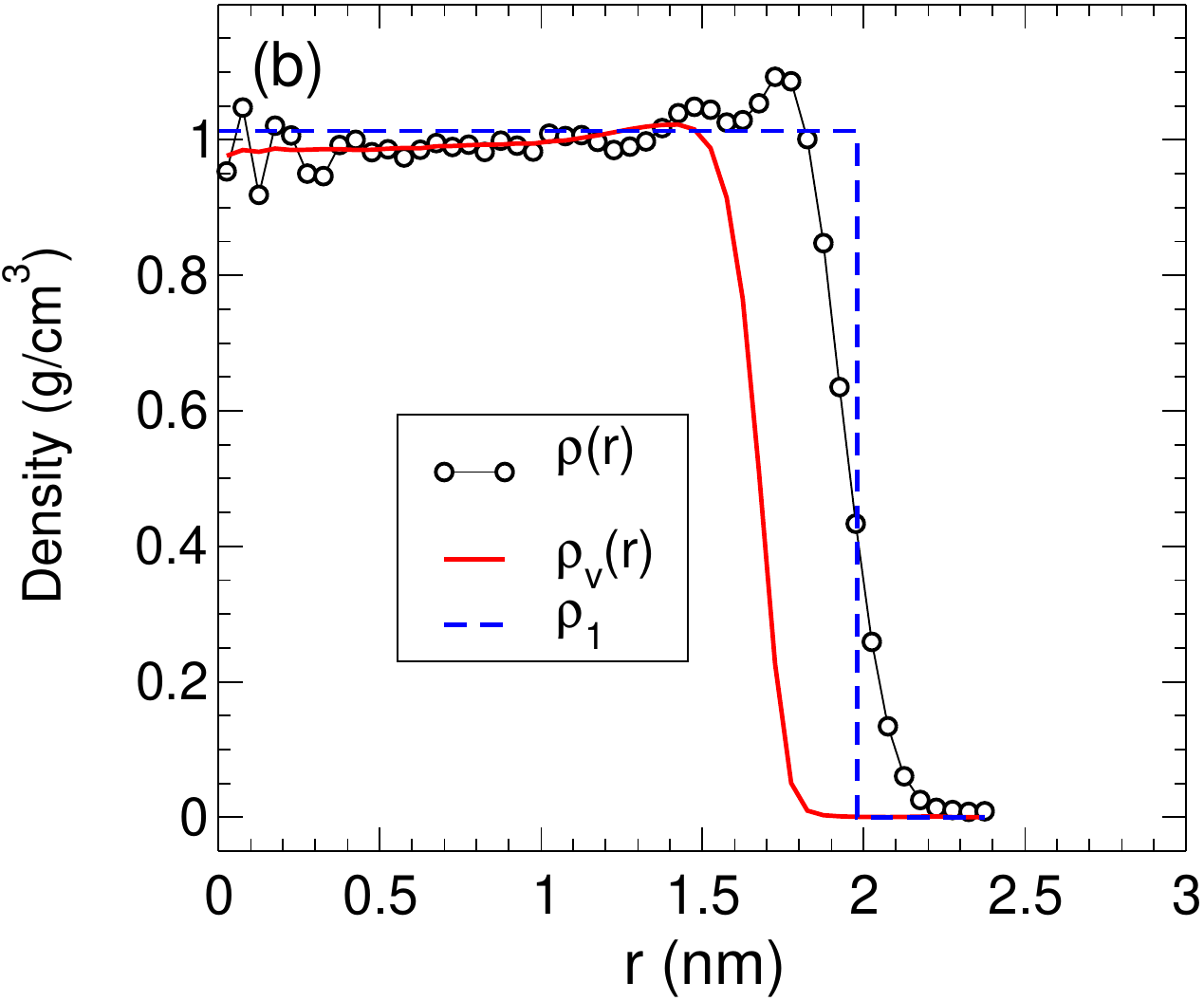}
\hspace{0.04\textwidth}
\caption{Obtaining effective nanodroplet density.
(a) Oxygen-oxygen structure factor, $S_{\rm OO}(q)$, for a droplet with
$N=1100$ at $T=200$~K in the low-$q$ region. The region surrounding
the first minimum is fitted with a log-parabolic function, and the
minimum of the fit defines $q_{1,\min}$. 
(b) Corresponding density profile $\rho(r)$, Voronoi cell-based density $\rho_v(r)$, and effective density $\rho_1$ obtained from $N_d$ and $q_{1, {\rm min}}$ (see Eqs.~(\ref{eq:R1}) and~(\ref{eq:rho1})).  For this example, 
$N_d=1100$,
$q_{1,{\rm min}}=2.270$~nm$^{-1}$,
$R_1 = 1.979$~nm,
and $\rho_1=1.013$~g/cm$^{3}$.
For comparison, 
$\sqrt{5/3} R_g = \sqrt{5/3}\times 1.54=1.988$~nm (where $R_g$ is the droplet's radius of gyration) and $\rho_c=0.983$~g/cm$^{3}$.
%The corresponding droplet radius is obtained from $R_1=4.4934/q_{1,\min}$.
}
\label{fig:q1min}
\end{figure}

To determine the effective droplet density as a function of temperature, we first identify the position of the first minimum, $q_{1,\rm min}$, in $S_{\rm OO}(q)$.
The region surrounding the minimum is fitted with a parabola using a logarithmic scale for $S_{\rm OO}(q)$, i.e., using,
\begin{equation}
    \ln S_{\rm OO}(q) = a + b (q - q_{1,\rm min})^2. 
    \label{eq:fit_parabola}
\end{equation}
The resulting fit yields the location of the minimum at $q_{1,\rm min}$, as shown in Fig.~\ref{fig:q1min}(a) for $N=1100$ at $T=200$~K. 
Also shown in Fig.~\ref{fig:q1min}(a) is the form factor of a sphere of uniform density~\cite{EvansWennerstrom1999},
\begin{equation}
P(q)=
\left[
3\frac{\sin(qR)-qR\cos(qR)}{(qR)^3}
\right]^2,
\label{eq:sphere_form_factor}
\end{equation}
the zeros of which are minima and satisfy,
\begin{equation}
\tan(qR)=qR.
\label{eq:tanQR}
\end{equation}
In Fig.~\ref{fig:q1min}(a), we evaluate $P(q)$ with $R=R_1$, an estimate of the droplet radius obtained from the first minimum in $S_{\rm OO}(q)$ defined by,
\begin{equation}
R_1 = \frac{4.4934}{q_{1,{\rm min}}},
\label{eq:R1}
\end{equation}
where $4.4934$ is the first nonzero root of $\tan x =x$, as arising from Eq.~(\ref{eq:tanQR}).
The figure shows that the locations of the second and third minima of $P(q; R=R_1)$ deviate from those of $S_{\rm OO}(q)$, likely because of the contributions from both the small-$q$ tail of molecular scale scattering and the radial density inhomogeneities shown in 
Fig.~\ref{fig:q1min}(b).  Our attempts to use core-shell-type form-factors to obtain better estimates of the droplet radius have not yet met with robust success, and so we here use $R_1$ as defined above.

We report uncertainties in $R_1$ using method (i) and confirm that method (ii) yields similar values of uncertainty.
% The corresponding {\color{red} "average" instead of "effective uniform" ?}  droplet mass density is defined as,
The corresponding average, or effective uniform, droplet mass density is defined as,
\begin{equation}
\rho_1=
\frac{N_d m_{\rm H_2O}}
{\frac{4}{3}\pi R_1^3},
\label{eq:rho1}
\end{equation}
where $m_{\rm H_2O}$ is the mass of a water molecule and $N_d$ is the average number of water molecules belonging to the droplet over the sampled configurations. This notation formally distinguishes the average liquid droplet size from the initial droplet size, $N$, used to define each simulation,  
since a few molecules escape the droplet to form a vapor phase surrounding the droplet during the simulation.
However, $| N - N_d|/N < 1\%$ in general and $< 0.01\% $ for $T\le 220$~K in our simulations.  
%\red{The quantity $\rho_1$ therefore represents the effective uniform density of a spherical droplet having radius $R$. REPETITIVE?}

The resulting $\rho_1$ for $N=1100$ and $T=200$~K is shown in Fig.~\ref{fig:q1min}(b) alongside $\rho(r)$, the density as a function of the distance $r$ from the nanodroplet center of mass, and a Voronoi cell-based version of the density $\rho_v(r)$ that is less affected by relatively poor statistics near the nanodroplet center~\cite{Malek2018NC}.  Figure~\ref{fig:q1min}(b) also illustrates that $\rho_1 > \rho_c$, where the core density $\rho_c$ is obtained by averaging $\rho_v(r)$ from $r=0$ to 0.5~nm (as reported in Ref.~\cite{Malek2018NC}).

\begin{figure}[!t]
\centering
\includegraphics[width=0.9\columnwidth]{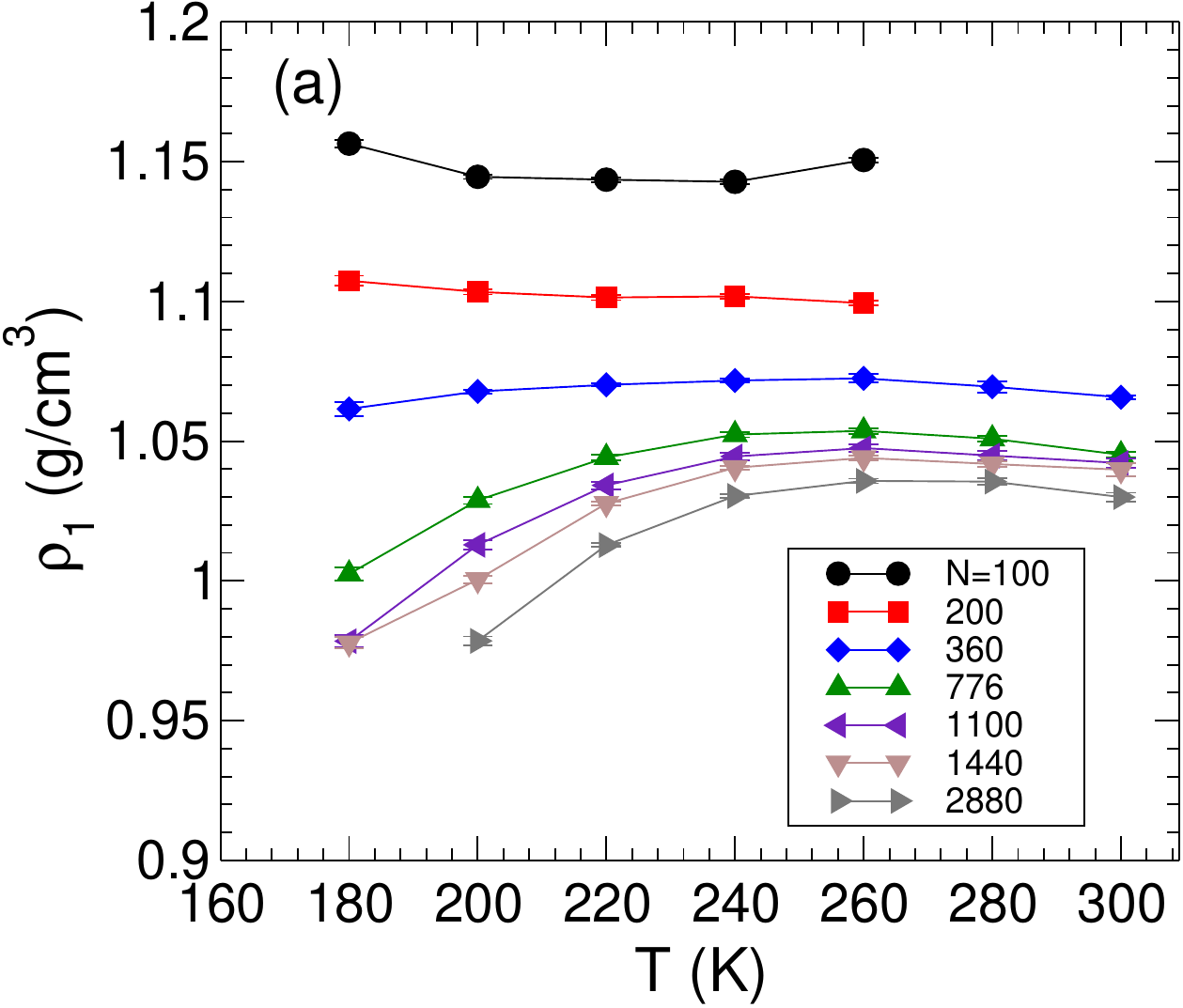}
\includegraphics[width=0.9\columnwidth]{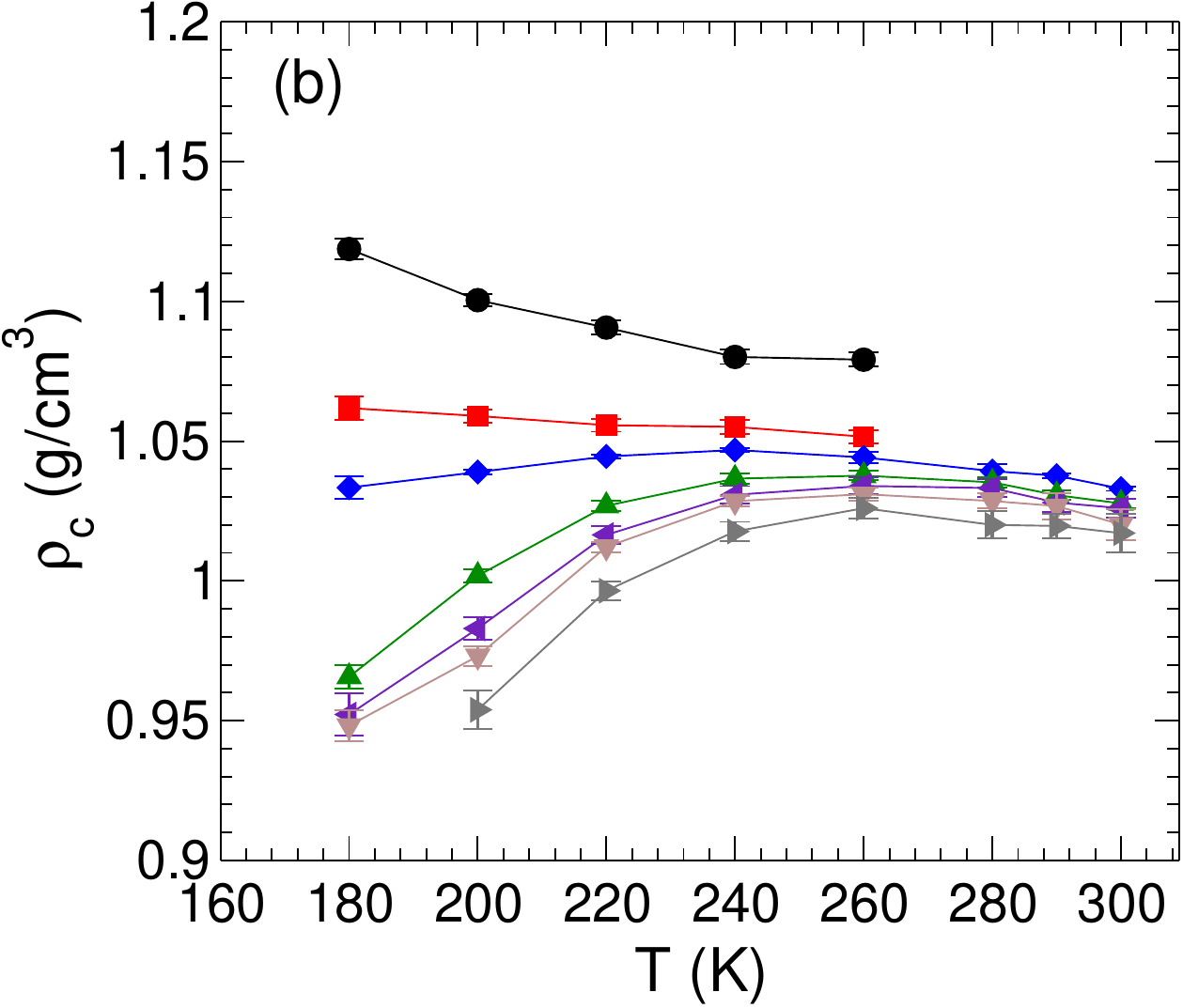}
\hspace{0.04\textwidth}
\includegraphics[width=0.9\columnwidth]{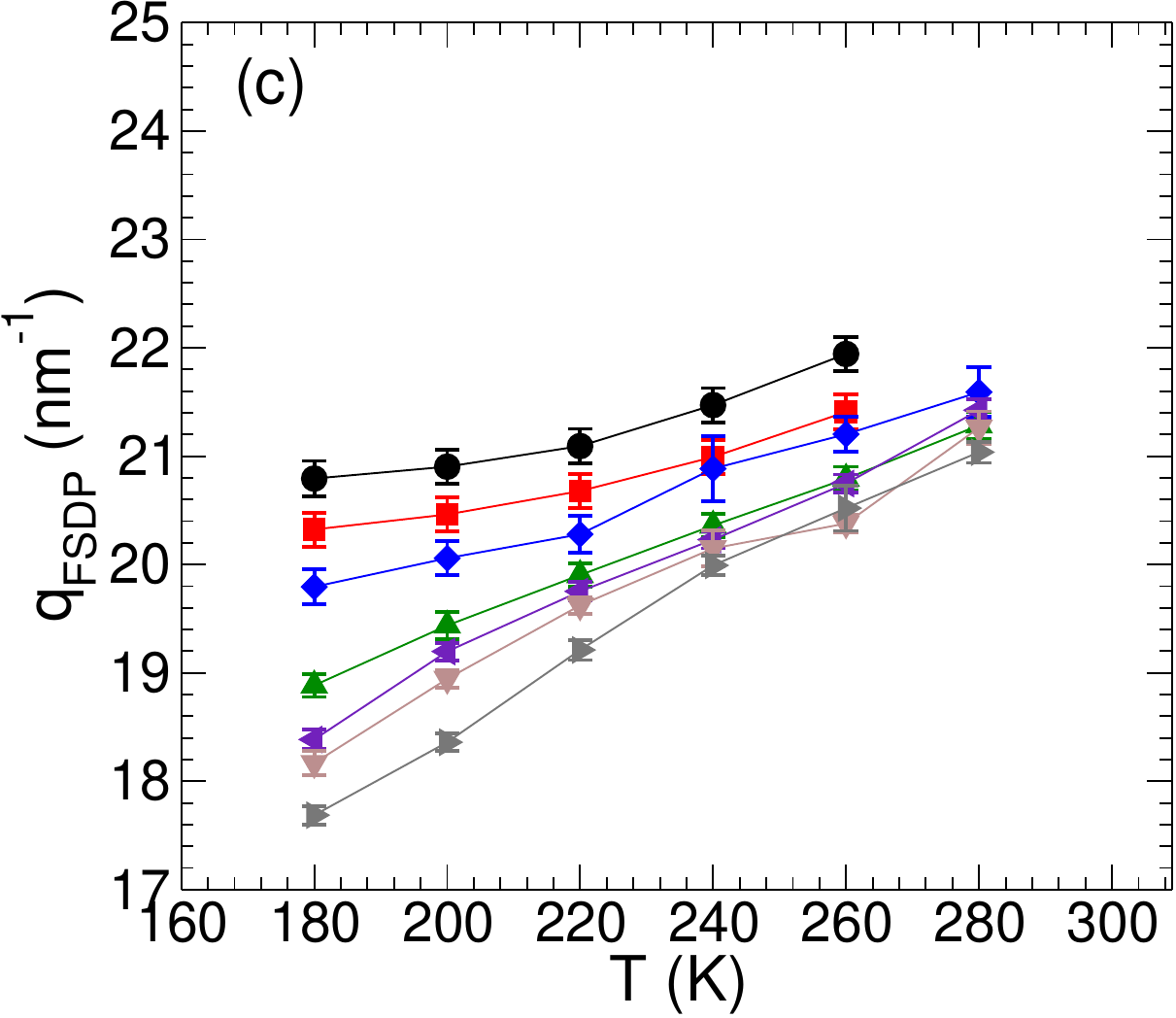}
\caption{Temperature dependence of (a) the effective uniform droplet
density, $\rho_1$, obtained from Eq.~(\ref{eq:rho1}) using the radius
$R_1$ determined from the first minimum of $S_{\rm OO}(q)$, (b) the core
density, $\rho_c$, reported previously in Ref.~\cite{Malek2018NC},
and (c) the position of the first sharp diffraction peak,
$q_{\scriptscriptstyle\mathrm{FSDP}}$.}
\label{fig:rho}
\end{figure}

In Fig.~\ref{fig:rho}(a) we plot $\rho_1$ as a function of $T$ for different $N$.  For $N \ge 360$,
$\rho_1$ exhibits a density maximum in $T$, similar to that observed for $\rho_c$ shown in Fig.~\ref{fig:rho}(b). 
%\blue{The values for $\rho_c$ were obtained directly from the density profiles in Ref.~\cite{Malek2018NC} by averaging XXXXXXX Voronoi cell-based measure of local density $\rho_v(r)$ less affected by relatively statistics near the nanodroplet center.  }
%and were reported previously in Ref.~\cite{Malek2018NC}, where the droplets were shown to possess a spatially inhomogeneous density distribution. 
Throughout the $T$ range studied, $\rho_1$ is systematically larger than $\rho_c$.  The difference is larger for smaller nanodroplets.  For larger nanodroplets, the difference is larger at lower $T$, where density inhomogeneities are more pronounced.
Despite the sensitivity of a single effective density to the value of radius used (given the $R^{-3}$ dependence) and to density inhomogeneities, $\rho_1$ recovers trends in $T$ for $N \ge 200$.

% This difference is consistent with the previously reported density inhomogeneity. If the droplet density were spatially uniform, the two density estimates would coincide. \red{[REWORD?  Include a figure with rho(r) and R1-rho1 step profile] Instead, the larger values of $\rho_1$ indicate that regions outside the core contribute a higher average density, consistent with the presence of a denser interfacial region surrounding a lower-density interior.}
% \red{Add: Given LDL-HDL density range, density is sensitive to R... bring up point later when saying pressure is not so sensitive.}

\subsubsection{Pressure from the first minimum in $S_{\rm OO}(q)$}

To further characterize the thermodynamic properties of the droplets, we use the radius obtained from the analysis of $S_{\rm OO}(q)$ to construct an effective EOS within the uniform-density model. The Laplace pressure is estimated from the curvature-corrected Laplace relation~\cite{Malek2019JCP},
\begin{equation}
P_L(R)=
\frac{2\gamma_w}{R}
\left(
\frac{1}{1+\delta/R}
\right),
\label{eq:laplace}
\end{equation}
where $P_L$ is the Laplace pressure, $\gamma_w$ is the planar liquid-vapor surface tension of water, and $\delta$ is the Tolman length.
Since the droplets are surrounded by a vapor with negligible pressure ($P_g \approx 0$), the Laplace pressure is approximately equal to the liquid pressure inside the droplet, $P_l \approx P_L$.
%\red{[HMMM  $R$ is the droplet radius obtained from the first minimum of $S(q)$, with $R=R_1$ and consequently $P_L(R)=P_L(R_1)$ throughout this work.]}
We thus obtain an estimate of the internal pressure within a nanodroplet simply by using $R_1$ in Eq.~(\ref{eq:laplace}) (using the estimates of $\gamma_w$ and $\delta$ discussed below)
and denote it as $P_L(R_1)$ throughout this work. 
We report uncertainties in $P_L(R_1)$ by propagating the uncertainty in $R_1$ using Eq.~(\ref{eq:laplace}).
For the remainder of the present work, we use $P_L$ (without an argument) to indicate the Laplace pressure calculated directly within nanodroplets in previous work~\cite{Malek2018JPCM,Malek2018NC,Malek2025PRL} and reported here for comparison with $P_L(R_1)$.
%\red{[REORDER]}
%The Tolman length quantifies the leading-order correction arising from interfacial curvature and describes how the surface tension of a curved interface differs from its planar value.
%\red{Since the droplets are surrounded by vacuum, the external vapor pressure is negligible and therefore $P_g \approx 0$.} 

\subsubsection{Surface tension}

The $T$ dependence of 
%the planar surface tension 
$\gamma_w$ that appears in Eq.~(\ref{eq:laplace}) is described using the IAPWS-E form [based on the International Association for the Properties of Water and Steam (IAPWS) representation] proposed by Rogers \textit{et al.}~\cite{Rogers2016},
\begin{equation}
%\begin{split}
\gamma_w(T)
%&=
=
B\tau^{\mu}(1+b\tau)
%\\
%&\quad+
+\gamma_0
\exp\!\left[-c\left(T-T_e\right)\right],
%\end{split}
\label{eq:iapwse}
\end{equation}
where,% $\tau$ is,
\begin{equation}
\tau = 1-\frac{T}{T^\prime_c},
\label{eq:iapwse_tau}
\end{equation}
$T^\prime_c$ is a critical temperature, $\mu$ is the critical exponent, $B$ and $b$ are fitting coefficients, $\gamma_0$ is the amplitude of the exponential contribution, $c$ controls its decay rate, and $T_e$ is the emergence temperature. Throughout this work, the parameter values corresponding to the TIP4P/2005 IAPWS-E fit of Ref.~\cite{Hrahsheh2024} are employed.

\begin{figure}[!t]
\centering
\includegraphics[width=0.9\columnwidth]{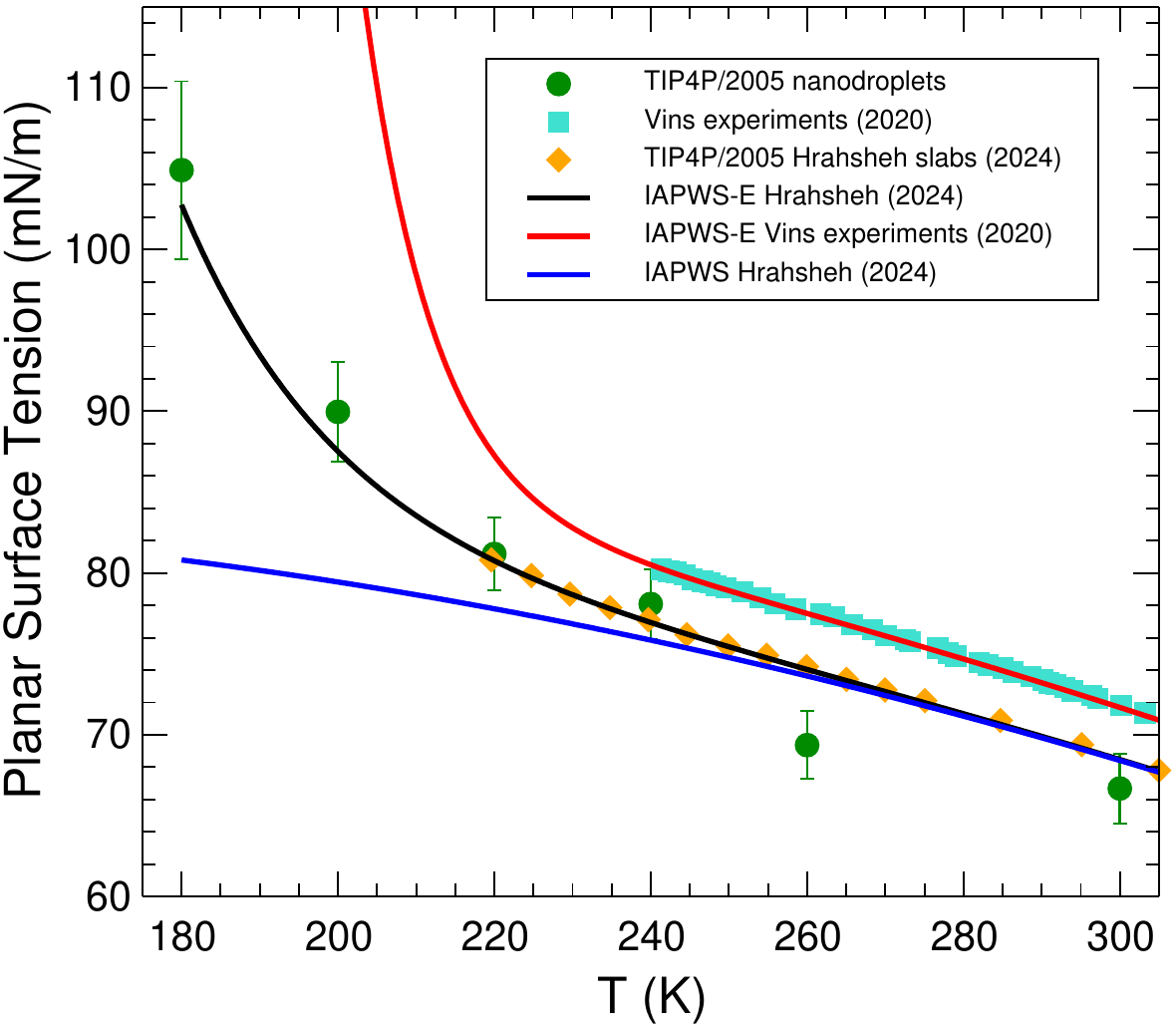}
\caption{$T$ dependence of the planar liquid-vapor surface
tension $\gamma_w$. TIP4P/2005 nanodroplet results from Ref.~\cite{Malek2019JCP} (green circles) are compared with slab geometry results (orange diamonds),  experimental data (cyan squares) and IAPWS and IAPWS-E representations. Non-nanodroplet data are obtained from Fig.~1 in Ref.~\cite{Hrahsheh2024}.}
\label{fig:gammaplannar}
\end{figure}

To determine the surface tension required in Eq.~(\ref{eq:laplace}), we compare in Fig.~\ref{fig:gammaplannar} $\gamma_w$ for TIP4P/2005 reported by Malek \textit{et al.}~from nanodroplet simulations~\cite{Malek2019JCP} with $\gamma_w$ from TIP4P/2005 slab geometries and both the IAPWS and IAPWS-E parameterizations, as reported by Hrahsheh \textit{et al.}~\cite{Hrahsheh2024}.
We note that Ref.~\cite{Malek2019JCP} provides different estimates of $\gamma_w$; in Fig.~\ref{fig:gammaplannar}, we show the one obtained from fits of nanodroplet data to the form of Eq.~(\ref{eq:laplace}) and that yielded $\delta = 0.055$~nm, which we employ in the present work.
While both parameterizations provide a reasonable description of the simulation data at higher $T$, the IAPWS-E form provides a noticeably better representation of the TIP4P/2005 surface tension throughout the deeply supercooled regime relevant to the present study. We therefore adopt the TIP4P/2005 IAPWS-E parameterization of Ref.~\cite{Hrahsheh2024} for the evaluation of $\gamma_w(T)$ via Eq.~(\ref{eq:iapwse}) for use in Eq.~(\ref{eq:laplace}). We note that the same IAPWS-E functional form was originally introduced to describe experimental surface-tension data~\cite{Rogers2016} and was subsequently shown to provide an improved representation of both experimental and TIP4P/2005 surface tensions~\cite{Hrahsheh2024}. The ability of the IAPWS-E form to describe both real water and the TIP4P/2005 model suggests that the additional low-$T$ contribution incorporated through the exponential term captures a physically meaningful feature of supercooled-water interfaces that is not accounted for by the standard IAPWS representation.

\subsubsection{EOS from the first minimum in $S_{\rm OO}(q)$}

\begin{figure*}[!t]
\centering
\includegraphics[width=0.95\textwidth]{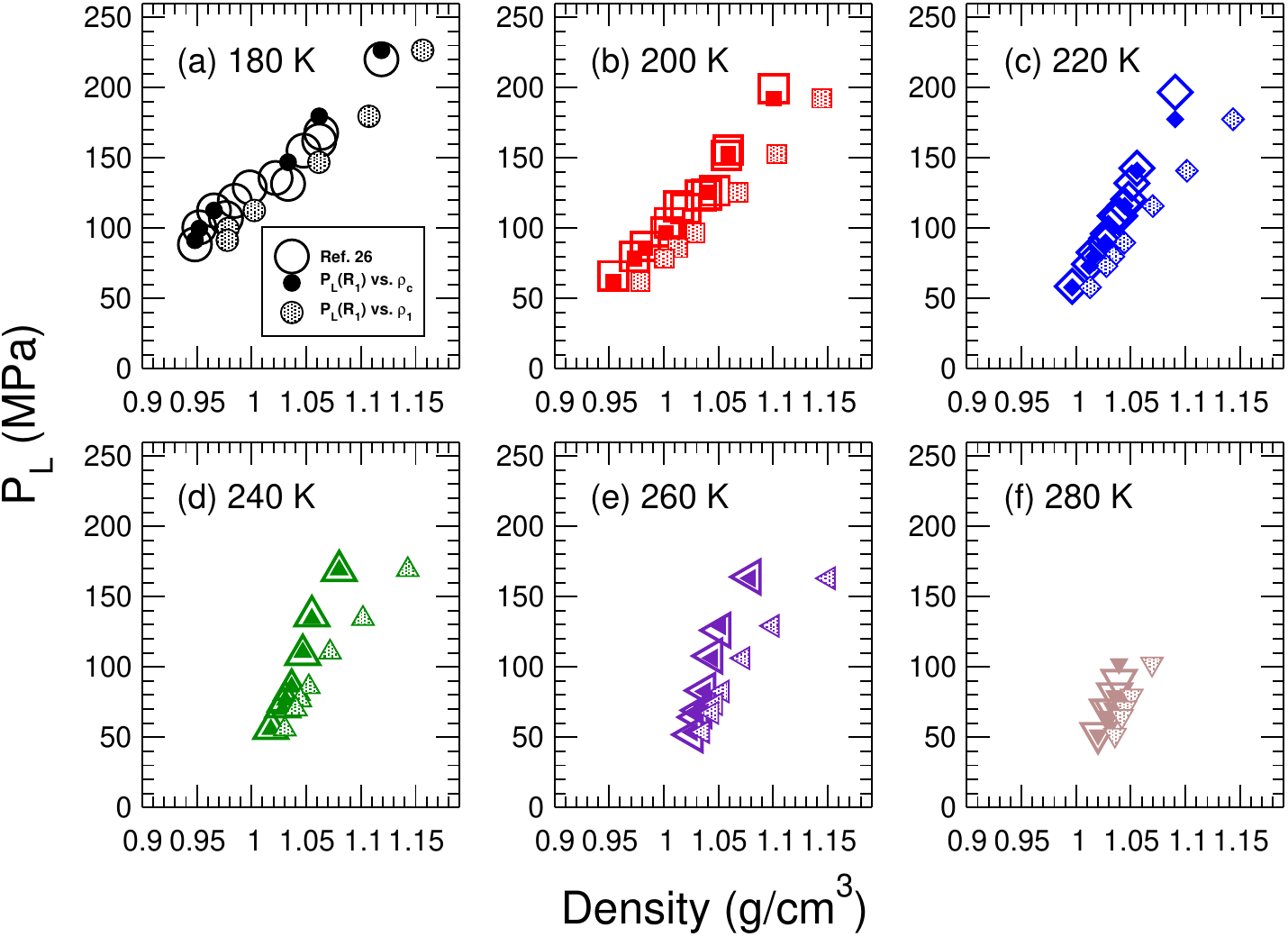}
\caption{Pressure-density isotherms for TIP4P/2005 water nanodroplets.
Large open symbols show the Laplace pressure, $P_L$, obtained from the pressure tensor as a function of the core density, $\rho_c$, as reported previously in Ref.~\cite{Malek2018NC}. Small filled symbols show
$P_L(R_1)$ calculated from Eq.~(\ref{eq:laplace}) using the radius
obtained from the first minimum of $S_{\rm OO}(q)$, plotted against the same $\rho_c$. Shaded symbols show the same $P_L(R_1)$ values
plotted against the effective uniform density, $\rho_1$, obtained from
Eq.~(\ref{eq:rho1}).}
\label{fig:EOS}
\end{figure*}

Using the calculated values of $R_1$, together with the $T$-dependent $\gamma_w$, we determine $P_L(R_1)$ via Eqs.~(\ref{eq:laplace}) and~(\ref{eq:iapwse}) corresponding to each droplet state point and thereby construct the effective droplet EOS shown in Fig.~\ref{fig:EOS}. 
% \red{[Worth noting, maybe later in the text, the shifts in density even at higher T, with bigger shifts for smaller droplets.  Shifts arise not only from gradients.  Density is sensitive to R.]}
The figure compares $P_L(R_1)$ with the EOS previously determined from direct calculation of $P_L$ within nanodroplets~\cite{Malek2018NC}.
% the normal and tangential components of the pressure tensor in Ref.~\cite{Malek2018NC}. 
The open symbols represent the pressure-tensor results reported in Ref.~\cite{Malek2018NC}, while the solid-filled symbols correspond to $P_L(R_1)$, both plotted as a function of $\rho_c$. 
The close agreement between the open and solid-filled symbols over all $T$ and $N$ indicates that $R_1$ is sufficient to accurately estimate the Laplace pressure, to the extent that $\gamma_w$, and its $T$ dependence, can be estimated as well.
% arises because both use $\rho_c$ as the measure of density, and because Eqs.~\ref{eq:laplace} and ~\ref{eq:iapwse} represent the data well.
The shaded symbols show the same $P_L(R_1)$ plotted as a function of $\rho_1$, with a resulting shift of the EOS to larger densities, reflecting the fact that $\rho_1 > \rho_c$.  The difference between $\rho_1$ and $\rho_c$ tends to be larger for larger densities (smaller nanodroplets) and persists over all $T$, and so does not only arise because of the density gradients that appear for larger droplets at lower $T$.  
%Density is overestimated by $R_1$ even when $\rho(r)$ monotonically decreases with $r$.
The main message of Fig.~\ref{fig:EOS} is that $R_1$ yields a good estimate of $P$ inside the droplet but overestimates the density of droplet cores, as evidenced by the horizontal shift of the shaded symbols away from the open symbols.

% The close agreement between the large open symbols, corresponding to the pressure-tensor results of Ref.~\cite{Malek2018NC}, and the small filled symbols, corresponding to the present $P_L(R_1)$ values, demonstrates that the pressure obtained using $R_1$ from the first minimum of $S(q)$ is consistent with that obtained independently from the pressure tensor. 

\subsubsection{Using the {\rm FSDP} as a proxy for density}

\begin{figure}[!t]
\centering
\includegraphics[width=0.9\columnwidth]{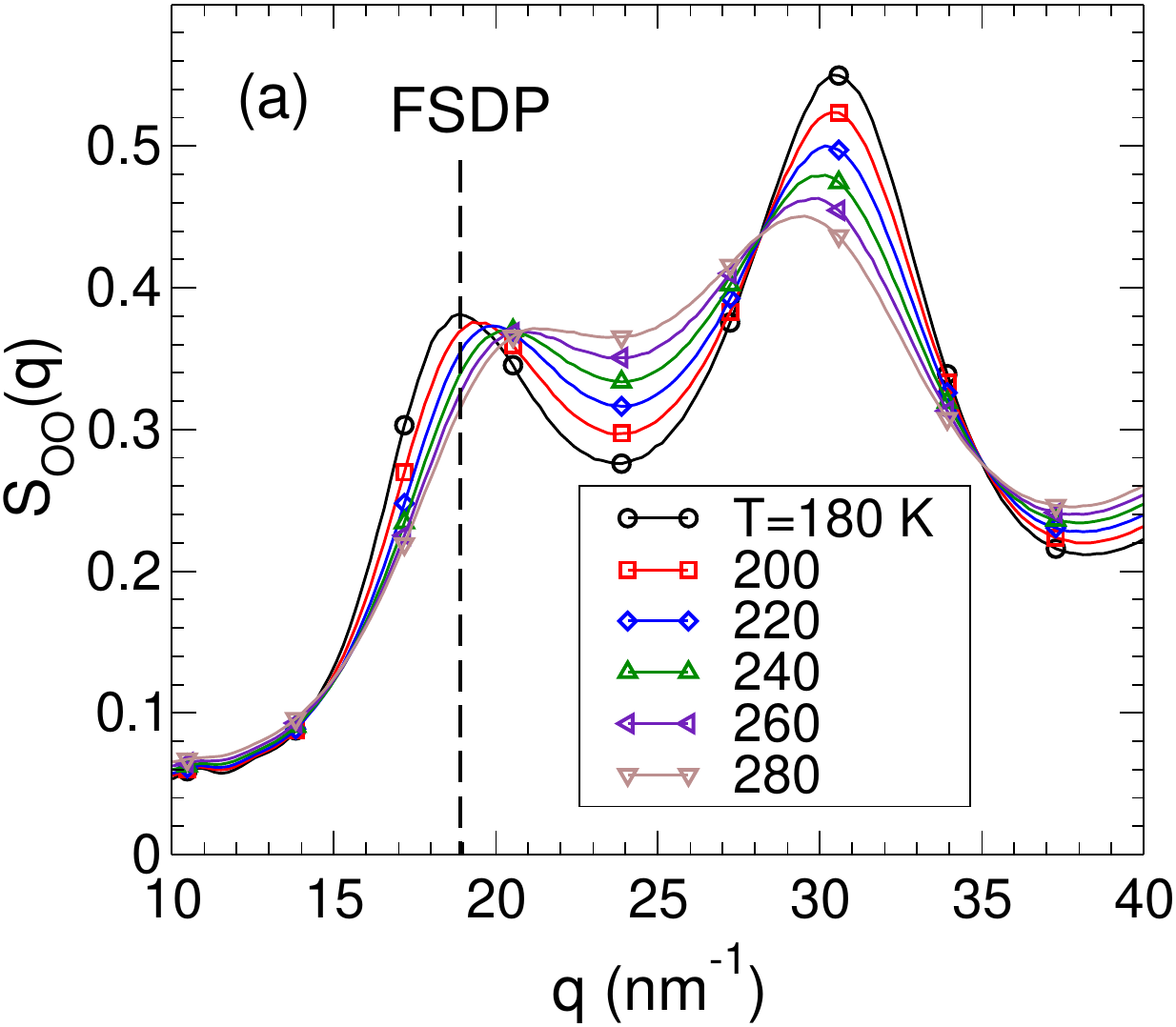}
\includegraphics[width=0.9\columnwidth]{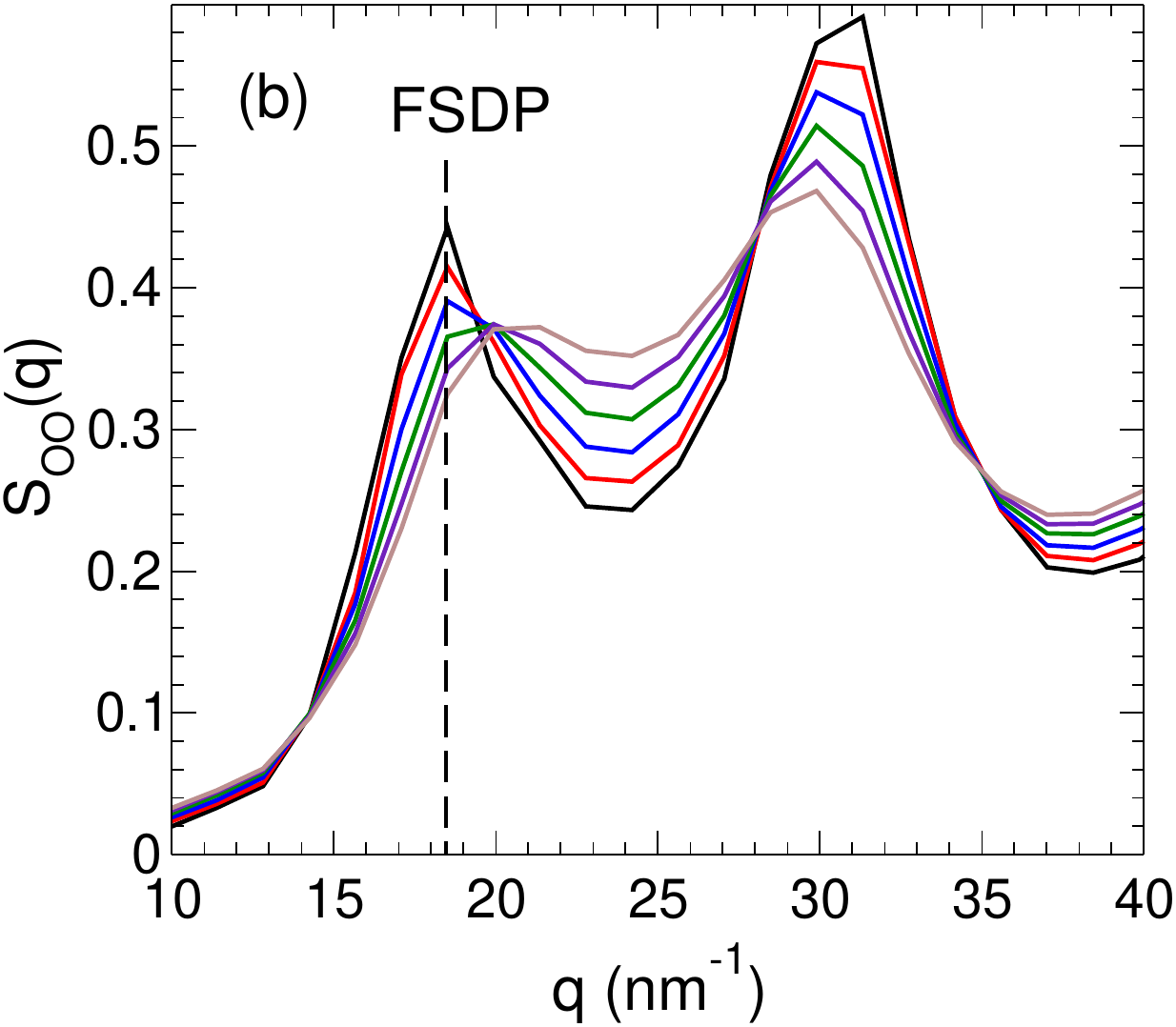}
\caption{Oxygen-oxygen structure factor, $S_{\rm OO}(q)$, in the high-$q$ region for (a) a droplet with $N=776$ water molecules and
(b) bulk water at a density of $\rho=1.002$~g/cm$^3$.
The vertical dashed lines indicate the FSDP positions at $T=180$~K.}
\label{fig:SQ_OO}
\end{figure}

In addition to the low-$q$ minimum used to determine the droplet radius, the high-$q$ region of $S_{\rm OO}(q)$ probes the local molecular structure of water. 
Figure~\ref{fig:SQ_OO} shows this region of $S_{\rm OO}(q)$ for a nanodroplet of size $N=776$ for various $T$. We focus here on the position of the FSDP, $q_{\scriptscriptstyle\mathrm{FSDP}}$ (near 20~nm$^{-1}$), and its dependence on $T$ and density, with the aim of using it as a proxy for density when determining $N_d$ is difficult, as it may be in experiment.  We calculate uncertainties in $q_{\scriptscriptstyle\mathrm{FSDP}}$ using method (ii).

As shown in Figs.~\ref{fig:rho}(c) and~\ref{fig:SQ_OO}, the FSDP shifts systematically to lower values of $q$ upon cooling. However, at first glance, a comparison of Figs.~\ref{fig:rho}(b) and~\ref{fig:rho}(c) indicates that $q_{\scriptscriptstyle\mathrm{FSDP}}$ is not a particularly good proxy for $\rho_c$, at least not in terms of $\rho_c(T)$ for a given $N$; there is no sign of a maximum in any of the $q_{\scriptscriptstyle\mathrm{FSDP}}(T)$ curves.  The exception is perhaps for larger $N \ge 1100$ and $T \le 240$~K, where 
the $T$ dependence of
$\rho_c(T)$ and $q_{\scriptscriptstyle\mathrm{FSDP}}(T)$ bear some resemblance.

\begin{figure}[!t]
\centering
\includegraphics[width=0.9\columnwidth]{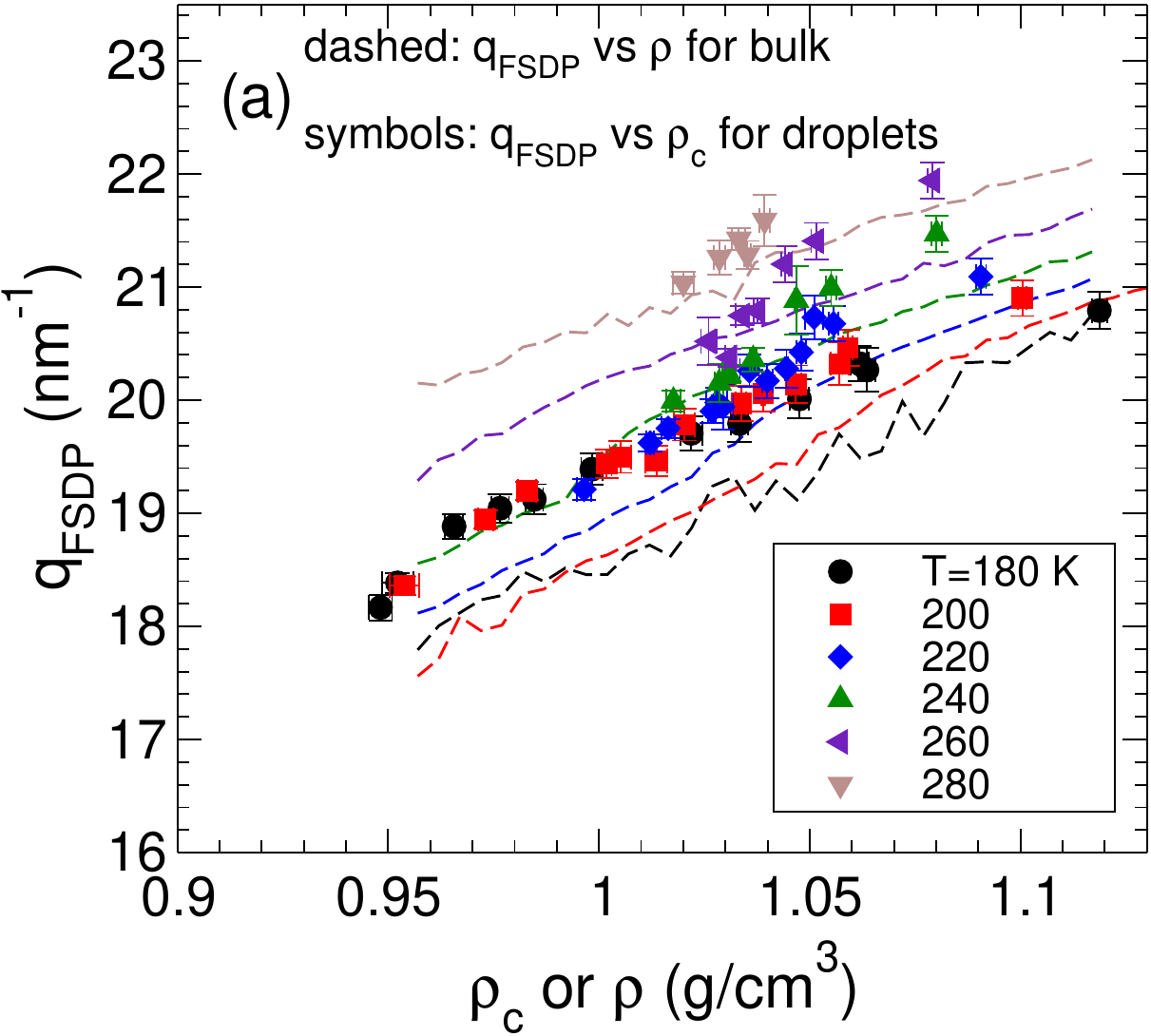}
\includegraphics[width=0.9\columnwidth]{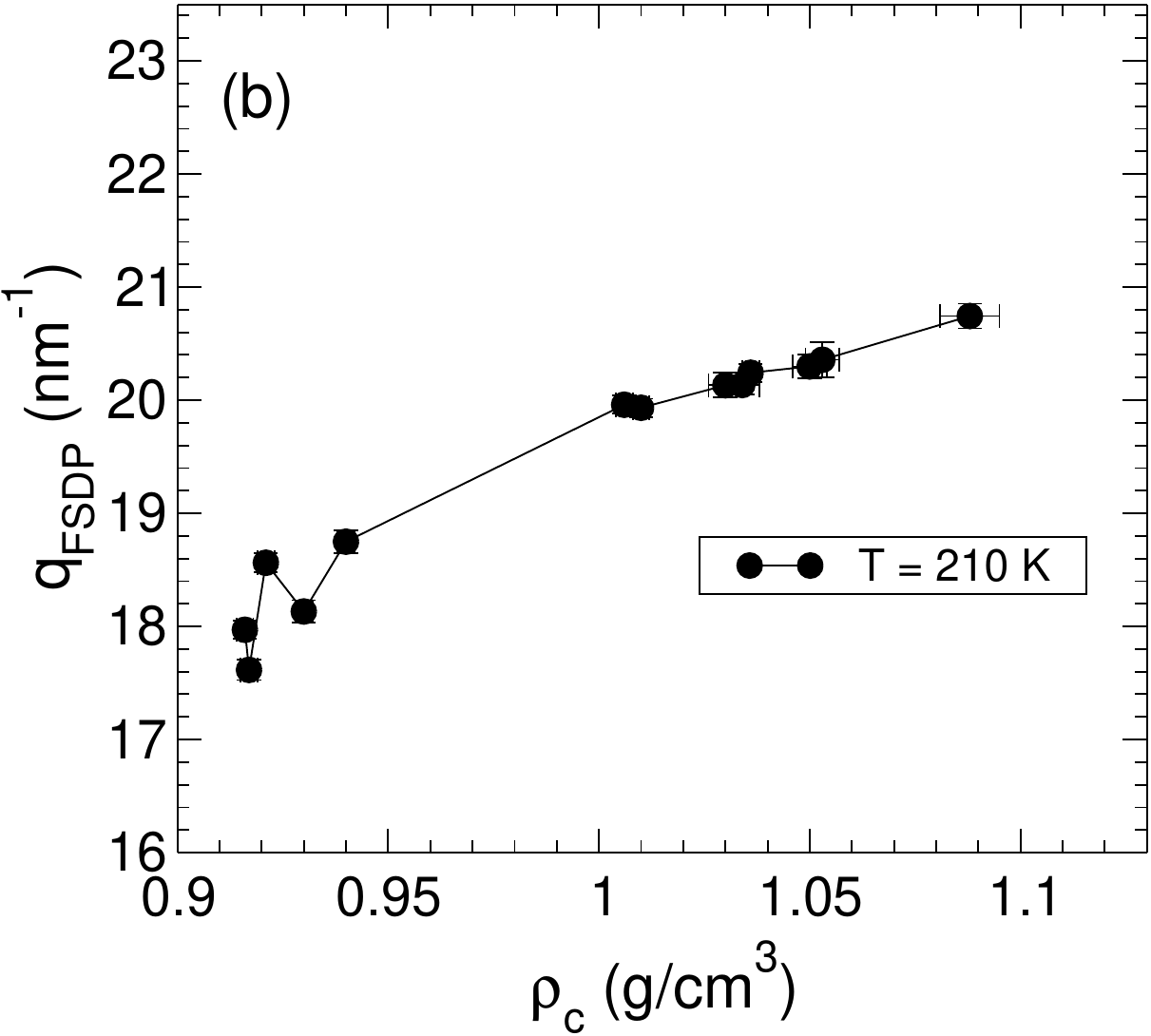}
\caption{
Position of the first sharp diffraction peak,
$q_{\scriptscriptstyle\mathrm{FSDP}}$, as a function of the droplet core density, $\rho_c$, for (a) TIP4P/2005, where symbols show the nanodroplet results,
while dashed curves show the corresponding bulk results, and for (b) WAIL nanodroplets at 210~K.}
\label{fig:qFSDP_rhoc}
\end{figure}

To further evaluate $q_{\scriptscriptstyle\mathrm{FSDP}}$ as a proxy for density, we plot $q_{\scriptscriptstyle\mathrm{FSDP}}(\rho_c)$ in  Fig.~\ref{fig:qFSDP_rhoc}(a)  and see a clear monotonic relationship for all $T$. 
% is observed between $q_{\scriptscriptstyle\mathrm{FSDP}}$ and $\rho_c$, with 
Also plotted is $q_{\scriptscriptstyle\mathrm{FSDP}}(\rho)$ (dashed lines) for corresponding $T$ for bulk TIP4P/2005, with $q_{\scriptscriptstyle\mathrm{FSDP}}$ nearly linear with the bulk density $\rho$.  For the bulk, the slopes of the $q_{\scriptscriptstyle\mathrm{FSDP}}(\rho)$ data are very similar for $T\le 240$~K and the data for 180~K and 200~K nearly overlap.  Thus,  $q_{\scriptscriptstyle\mathrm{FSDP}}$ appears to be a good proxy for $\rho$ at a given $T$ in the bulk.  
For the nanodroplets as well,  $q_{\scriptscriptstyle\mathrm{FSDP}}(\rho_c)$ is fairly linear at a given $T$. 
For $\rho_c \lesssim 1.03$~g/cm$^3$, the nanodroplet data nearly overlap for all $T\leq220$~K. This overlap indicates that droplets having the same core density possess nearly the same FSDP position within this deeply supercooled regime. At higher densities, however, the curves separate systematically, indicating an increasing $T$ dependence of the relationship between $q_{\scriptscriptstyle\mathrm{FSDP}}$ and $\rho_c$.
% ... the lowest-$T$ data exhibiting nearly the same trend, while systematic deviations become more apparent at higher temperatures. These results show that the position of the FSDP evolves systematically with the density of the droplet core, while $T$-dependent differences become increasingly apparent at higher $T$.
Notably, Fig.~\ref{fig:qFSDP_rhoc}(a) also shows that the droplet data are shifted relative to the corresponding bulk curves at the same core density.
This difference is expected because
$S_{\rm OO}(q)$ is calculated using the entire droplet, whereas $\rho_c$ characterizes
only the bulk-like interior region. 
% \red{[IS THE REST OF THE PARAGRAPH REPETITIVE?]}
% The droplets are spatially
% inhomogeneous, with a denser subsurface region surrounding the core, and
% this region also contributes to the calculated $S(q)$. Consequently, the
% FSDP reflects structural correlations throughout the droplet rather than
% those associated exclusively with the core density. The systematic shift
% relative to the bulk behavior can therefore be attributed, at least in
% part, to the contribution of the denser subsurface region to the droplet
% structure factor.

\begin{figure}[!t]
\centering
\includegraphics[width=0.9\columnwidth]{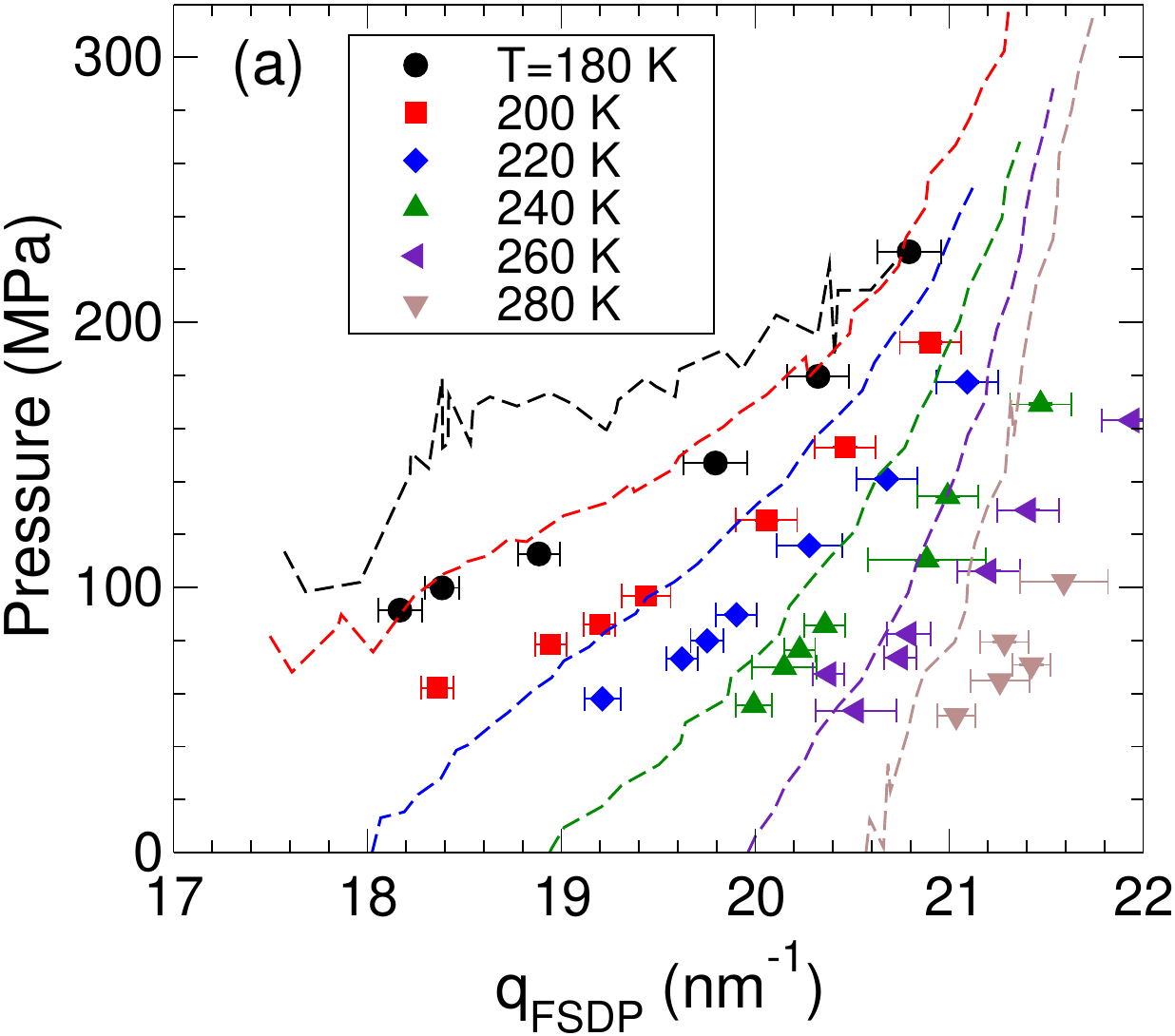}
\includegraphics[width=0.9\columnwidth]{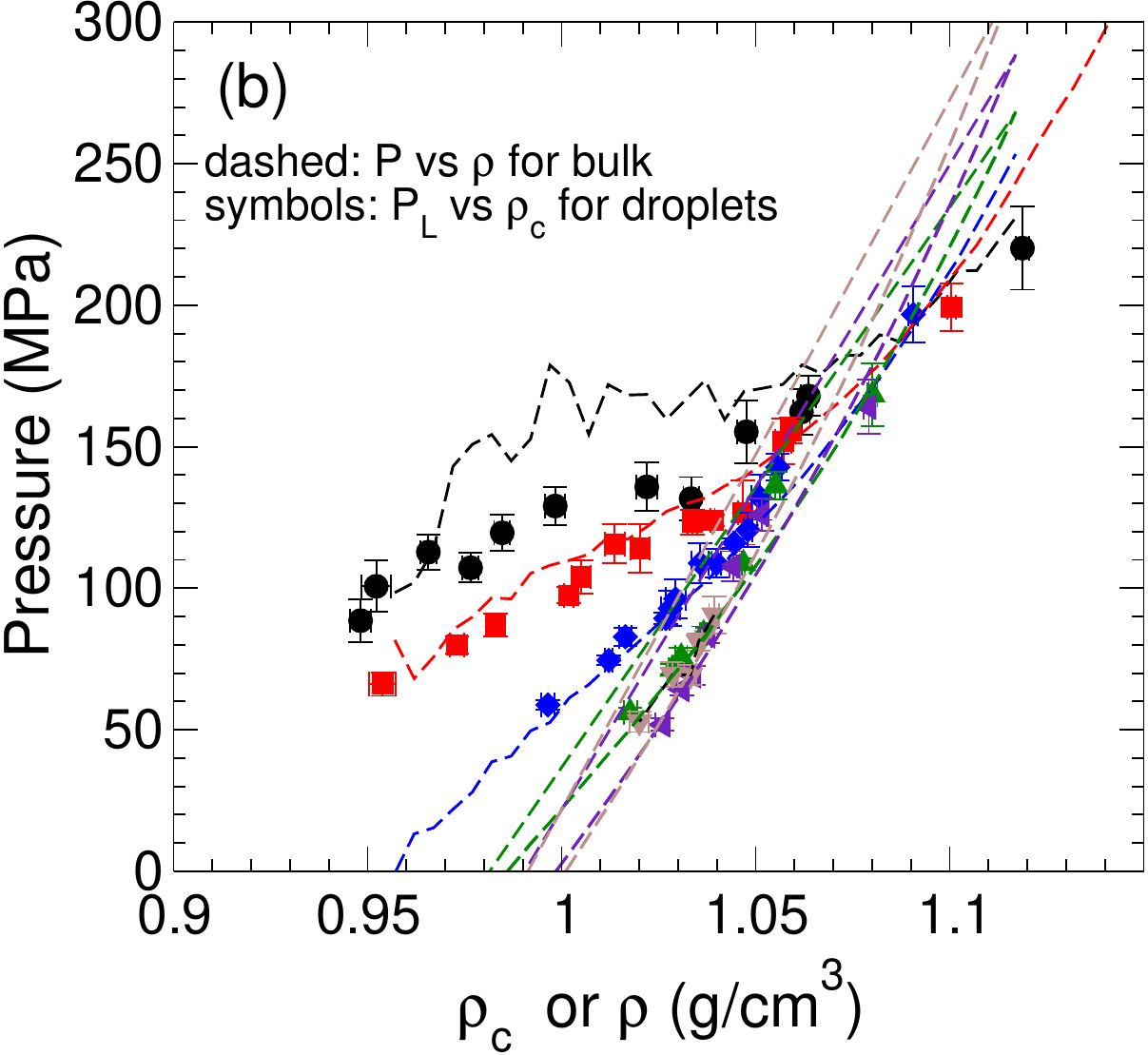}
\caption{TIP4P/2005 isotherms of the Laplace pressure: (a) $P_L(R_1)$, obtained from $S_{\rm OO}(q)$, as a function of $q_{\scriptscriptstyle\mathrm{FSDP}}$, 
and (b) $P_L$, obtained from pressure tensor calculation, as a function of the core density $\rho_c$ (nanodroplet data are reproduced from Ref.~\cite{Malek2018NC}). In both panels symbols are for nanodroplets while dashed lines present results from bulk simulations.}
\label{fig:PL_qFSDP}
\end{figure}

Having established a direct relationship between the FSDP position and the droplet density, we now examine how this structural descriptor is related to the thermodynamic state of the droplet. Figure~\ref{fig:PL_qFSDP}(a) shows $P_L(R_1)$ as a function of $q_{\scriptscriptstyle\mathrm{FSDP}}$. For each $T$, a clear monotonic relationship is observed between $P_L(R_1)$ and $q_{\scriptscriptstyle\mathrm{FSDP}}$. Increasing Laplace pressure is accompanied by a systematic shift of the FSDP toward larger wave vectors, whereas lower Laplace pressures are associated with smaller values of $q_{\scriptscriptstyle\mathrm{FSDP}}$. The data form distinct $T$-dependent branches rather than collapsing onto a single curve, demonstrating that although pressure is strongly correlated with the FSDP position, the relationship retains an explicit temperature dependence over the range investigated.

The $T$ dependence observed in Fig.~\ref{fig:PL_qFSDP}(a) does not contradict the nearly overlapping low-$T$ data in Fig.~\ref{fig:qFSDP_rhoc}(a), which shows that, for $\rho_c \lesssim 1.03$~g/cm$^3$, droplets with the same core density possess nearly identical values of $q_{\scriptscriptstyle\mathrm{FSDP}}$. In contrast, the Laplace pressure is obtained from Eq.~(\ref{eq:laplace}), which depends not only on the droplet radius but also explicitly on the $T$-dependent surface tension, $\gamma_w(T)$. Consequently, droplets with similar FSDP positions can exhibit different pressures because the surface tension varies with $T$. The distinct $T$ branches observed in Fig.~\ref{fig:PL_qFSDP}(a) therefore reflect the explicit $T$ dependence of the Laplace relation rather than a breakdown of the correlation between $q_{\scriptscriptstyle\mathrm{FSDP}}$ and $\rho_c$.

Taken together, Figs.~\ref{fig:qFSDP_rhoc}(a) and
\ref{fig:PL_qFSDP} show that the relationship between $P_L(R_1)$ and
$q_{\scriptscriptstyle\mathrm{FSDP}}$ provides a structural proxy for the
EOS and exhibits the corresponding trends in the thermodynamic behavior of the droplets.  Notably, upon cooling, the $P_L(R_1)$--$q_{\scriptscriptstyle\mathrm{FSDP}}$ isotherms become progressively flatter, consistent with the increase in isothermal compressibility $\kappa_T$
seen in the $P_L$--$\rho_c$ EOS shown in Fig.~\ref{fig:PL_qFSDP}(b). The bulk isotherms show the same progression, 
both for  $P$--$q_{\scriptscriptstyle\mathrm{FSDP}}$ [Fig.~\ref{fig:PL_qFSDP}(a)] and for $P$--$\rho$ [Fig.~\ref{fig:PL_qFSDP}(b)],
indicating that this feature of the bulk thermodynamic
behavior is retained in the nanodroplet $P_L(R_1)$--$q_{\scriptscriptstyle\mathrm{FSDP}}$
relationship.

% \blue{[Claify that pressures in Fig. 7a and 7b are different, and that Fig. 7b data is reproduced from Nat. Comm. paper.  You can do this in the caption.]}

%%%%%%%%%%%%%%%%%%%%%%%
%%%%%%%%%%%%%%%%%%%%%%%
%  NEW WAIL SECTION
%%%%%%%%%%%%%%%%%%%%%%%
%%%%%%%%%%%%%%%%%%%%%%%

\subsection{WAIL}

We first examine whether the Laplace pressure obtained using the radius
$R_1$ determined from $S_{\rm OO}(q)$ captures the LLPT previously
observed in WAIL nanodroplets~\cite{Malek2025PRL}. The WAIL droplets
were simulated at $T=210$~K, where decreasing droplet size increases the
Laplace pressure and drives the droplet core from LDL to HDL. To calculate
$P_L(R_1)$, we again use the curvature-corrected Laplace relation in Eq.~(\ref{eq:laplace}),
as for TIP4P/2005. The planar surface tension at $210$~K is obtained from
the IAPWS-E fit for WAIL reported by Weldon and Wang~\cite{Weldon2024}.
Using the WAIL parameters from their Table~IV,
$T^\prime_c=711$~K, $\mu=11/9$, $B=265.926$~mN/m,
$b=-0.758$, $c=0.0766$~K$^{-1}$, $T_e=230.703$~K, and
$\gamma_0=1$~mN/m. Substitution into Eqs.~(\ref{eq:iapwse_tau}) and~(\ref{eq:iapwse}) (with $\delta = 0.055$~nm, assumed from the value for TIP4P/2005) then gives
$\gamma_w(210~\mathrm{K})
=85.7$~mN/m. This value is used in Eq.~(\ref{eq:laplace}) to calculate
$P_L(R_1)$ for the WAIL nanodroplets.

%\blue{[Maybe show this? It's impressive that it works so well.  Easier than computing the pressure tensor!]})
%, and so for WAIL we only show $P_L(R_1)$ in the present work.

\begin{figure}[!t]
\centering
\includegraphics[width=0.9\columnwidth]{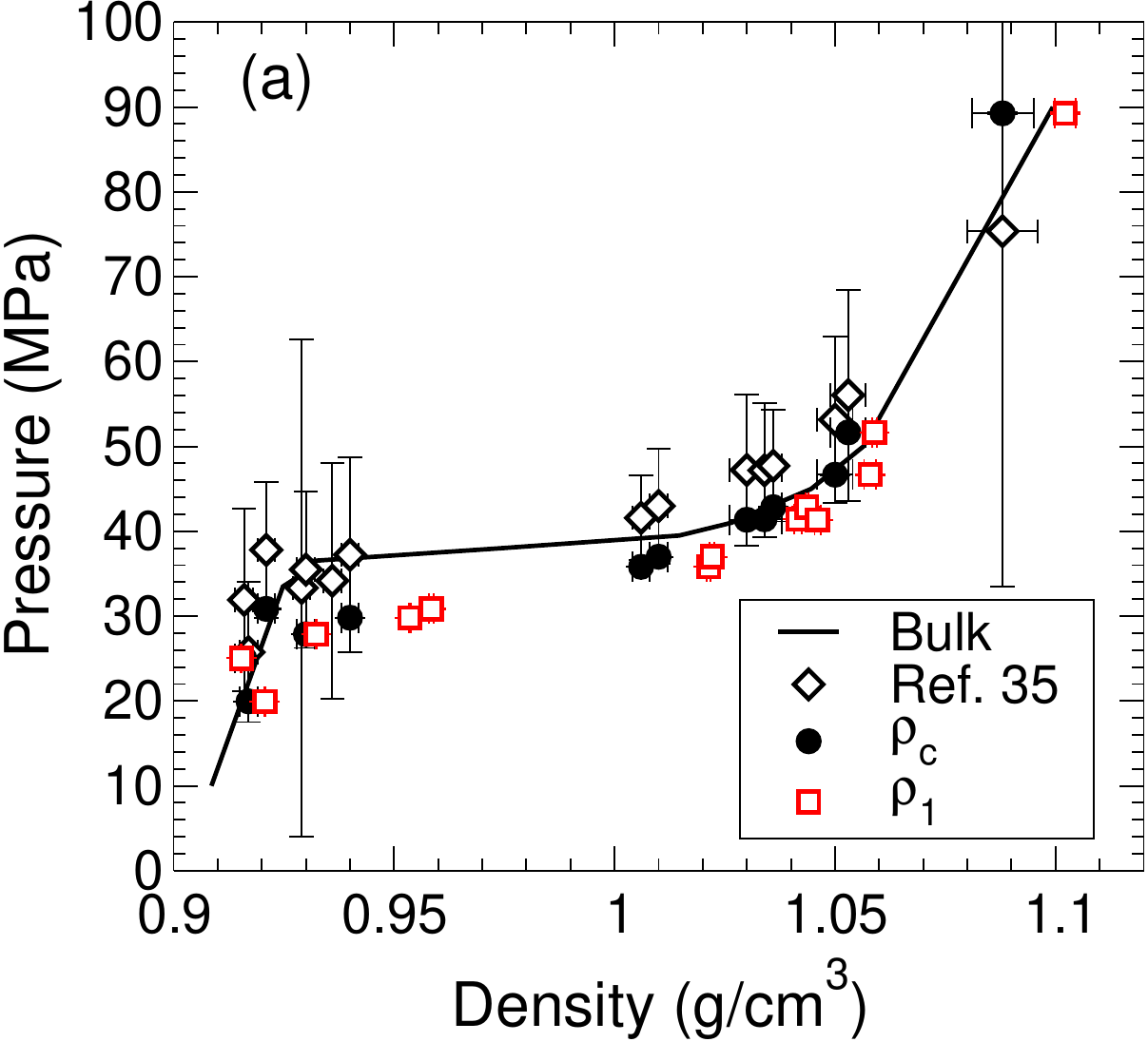}
\includegraphics[width=0.9\columnwidth]{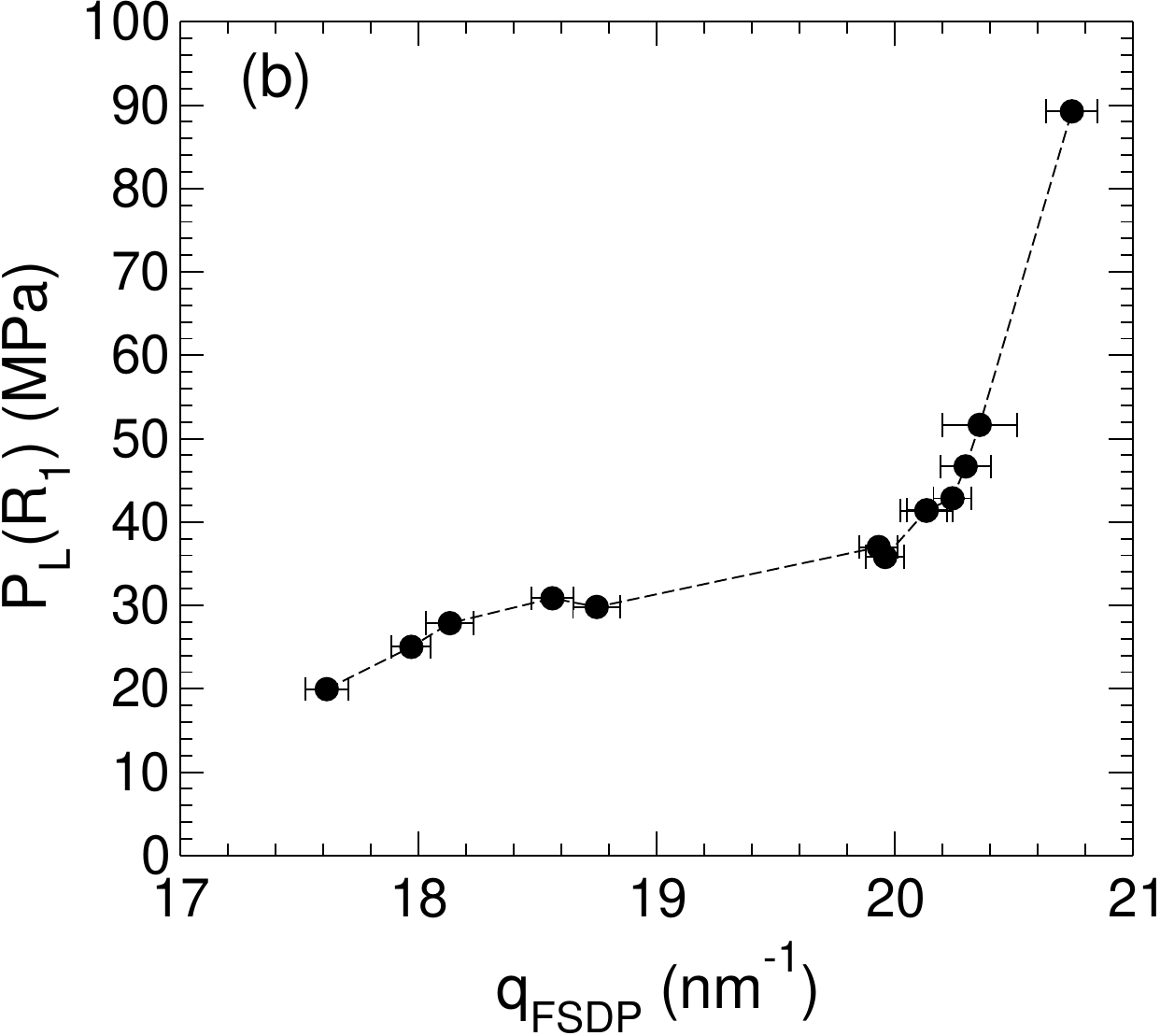}
\caption{Laplace pressure for the WAIL model at 210~K.  Panel (a) shows $P_L(R_1)$ as a function of $\rho_c$ (circles) and $\rho_1$ (squares), $P_L$ as a function of $\rho_c$ from Ref.~\cite{Malek2025PRL}, and the bulk result for $P$ as a function of $\rho$ (solid line). Panel (b) shows $P_L(R_1)$ as a function of  $q_{\scriptscriptstyle\mathrm{FSDP}}$ (with symbols connected by dashed line segments).   
We emphasize that the quantities $P_L(R_1)$, $\rho_1$, and $q_{\scriptscriptstyle\mathrm{FSDP}}$ are obtained from the $S_{\rm OO}(q)$ of nanodroplets. 
%\red{[Check a version of Fig. 8a that includes P from the PRL.]}
}
% \label{fig:PL_density_WAIL}
\label{fig:PL_WAIL}
\end{figure}

Figure~\ref{fig:PL_WAIL}(a) shows $P_L(R_1)$ as a function of $\rho_c$ and of $\rho_1$,
together with $P_L$ as a function of $\rho_c$ from Ref.~\cite{Malek2025PRL} and the bulk WAIL EOS at $T=210$~K. 
We note that the comparison of $P_L(R_1)$ to $P_L$ shows good agreement; $P_L(R_1)$ is systematically lower than $P_L$, but falls within the  statistical uncertainty of $P_L$. 
The pressure-density
behavior obtained using $R_1$ clearly captures the LLPT. At low pressure,
the droplets occupy the LDL region, followed by a rapid increase in
density over a relatively narrow pressure range as the droplets transform
to HDL. This behavior is observed whether $P_L(R_1)$ is plotted against
$\rho_c$ or $\rho_1$, showing that the transition can be recovered entirely using
the radius obtained from the low-$q$ region of
$S_{\rm OO}(q)$. Moreover, the calculated pressures follow the bulk
WAIL EOS closely through the LDL, transition, and HDL regions. The
$\rho_1$ representation is shifted to higher density relative to
$\rho_c$, as was also observed for TIP4P/2005, reflecting the difference
between representing the entire (possibly spatially inhomogeneous) droplet by a
single effective density and using the density of its bulk-like core.
Importantly, this shift in density does not obscure the LLPT; i.e. both
$\rho_c$ and $\rho_1$ retain the characteristic pressure-density change
between the LDL and HDL states.

% \begin{figure}[!t]
% \centering
% \includegraphics[width=0.9\columnwidth]{FIGS/EPS-PDF/PL-qFSDP-WAIL.pdf}
% \caption{WAIL Laplace pressure, $P_L(R_1)$, as a function of the
% position of the first sharp diffraction peak,
% $q_{\scriptscriptstyle\mathrm{FSDP}}$, at $T=210$~K.}
% \label{fig:PL_qFSDP_WAIL}
% \end{figure}

We next examine how the LLPT is reflected in the position of the FSDP.
Figure~\ref{fig:qFSDP_rhoc}(b) shows
$q_{\scriptscriptstyle\mathrm{FSDP}}$ as a function of $\rho_c$ for the WAIL nanodroplets at $T=210$~K. A clear relationship
is observed between $q_{\scriptscriptstyle\mathrm{FSDP}}$ and $\rho_c$
over the entire density range. In the LDL region,
$q_{\scriptscriptstyle\mathrm{FSDP}}$ is located at lower wave vectors,
whereas the transition to HDL is accompanied by a rapid increase in both
$\rho_c$ and $q_{\scriptscriptstyle\mathrm{FSDP}}$. At higher density,
the FSDP continues to shift toward larger $q$ as the droplets enter the
HDL region. Thus, the change in density across the LLPT is accompanied
by a corresponding change in the FSDP position. 
In particular, the gap between the LDL and HDL densities is
accompanied by a corresponding gap in
$q_{\scriptscriptstyle\mathrm{FSDP}}$, so that the separation between
the two liquid states is also apparent in reciprocal space.
This shows that the
structural transformation between LDL and HDL observed previously from
the droplet core density~\cite{Malek2025PRL} is also directly reflected
in $S_{\rm OO}(q)$ through $q_{\scriptscriptstyle\mathrm{FSDP}}$.

% \begin{figure}[!t]
% \centering
% \includegraphics[width=0.9\columnwidth]{FIGS/EPS-PDF/qFSDP-rhoc-WAIL.pdf}
% \caption{Position of the first sharp diffraction peak,
% $q_{\scriptscriptstyle\mathrm{FSDP}}$, as a function of the droplet core
% density, $\rho_c$, for WAIL nanodroplets at $T=210$~K.}
% \label{fig:qFSDP_rhoc_WAIL}
% \end{figure}

Having shown that the FSDP position changes systematically with the
core density across the LLPT, we next examine its relationship with the
Laplace pressure. Figure~\ref{fig:PL_WAIL}(b) shows $P_L(R_1)$ as a
function of $q_{\scriptscriptstyle\mathrm{FSDP}}$ for the WAIL
nanodroplets at $T=210$~K. A clear monotonic relationship is observed
between the two quantities. At low pressure, corresponding to the LDL
region, $q_{\scriptscriptstyle\mathrm{FSDP}}$ remains at lower values.
As $P_L(R_1)$ increases through the transition region,
$q_{\scriptscriptstyle\mathrm{FSDP}}$ shifts rapidly toward larger wave
vectors, followed by the higher values characteristic of the HDL region.
The pressure dependence of the FSDP therefore follows the same
LDL-to-HDL evolution observed in the pressure-density behavior in
Fig.~\ref{fig:PL_WAIL}(a). Together with
Fig.~\ref{fig:qFSDP_rhoc}(b), these results show that the structural
change across the WAIL LLPT is reflected directly in the FSDP position,
which varies systematically with both the core density and the Laplace
pressure obtained from $S_{\rm OO}(q)$.

\section{Discussion and Conclusions}

Appendices A and B show that all of the results obtained above are reproduced when using $I(q)$ instead of $S_{\rm OO}(q)$. In this section, we refer only to $S_{\rm OO}(q)$ but with the understanding that it can be replaced by $I(q)$.

The present work demonstrates systematic relationships between reciprocal-space structural information and the thermodynamic properties of supercooled water nanodroplets.
% \blue{In the following, we will refer only to $S_{\rm OO}(q)$ with the understanding that it can be replaced by $I(q)$.}
By reanalyzing molecular dynamics trajectories reported previously in Refs.~\cite{Malek2018NC} and~\cite{Malek2025PRL}, we show that the first minimum of $S_{\rm OO}(q)$ provides an effective estimate of the droplet radius, $R_1$, from which the Laplace pressure, $P_L(R_1)$, can be calculated and an approximate average density, $\rho_1$, can be determined if the number of molecules in the droplet, $N_d$, is known. 
The requirement of knowing $N_d$ will limit the experimental determination of $\rho_1$ when $N_d$ is not independently available.  
$\rho_1$ retains the temperature dependence of the core density, $\rho_c$, including the characteristic density maximum, but is systematically higher, in part because it represents the entire droplet and therefore includes contributions from the denser subsurface region. Consequently, the pressure-density EOS expressed in terms of $\rho_1$ is shifted to higher densities relative to that obtained using $\rho_c$.

Encouragingly, $P_L(R_1)$ is in quantitative agreement with the independently determined pressure-tensor EOS reported previously~\cite{Malek2018NC} over the full temperature range. This agreement, obtained using the curvature-corrected Young-Laplace relation together with the independently determined TIP4P/2005 surface tension and Tolman length, also indicates that the IAPWS-E representation of $\gamma_w(T)$ is appropriate for the present calculation. The pressure is relatively insensitive to uncertainty in $R_1$ because its leading radius dependence is $R_1^{-1}$, whereas $\rho_1\propto R_1^{-3}$ and is therefore substantially more sensitive to the definition or estimates of the radius. The anomalous increase in $\gamma_w$ upon cooling further increases the Laplace pressure attainable at a given droplet radius, allowing high pressures to be reached in larger supercooled droplets than would be possible if $\gamma_w$ remained small. Conversely, a smaller surface tension would require smaller droplets to reach pressures above $P_c$.

The analysis of $S_{\rm OO}(q)$ in the region of the FSDP provides a complementary description of the structural evolution within the droplets, without requiring a knowledge of $N_d$. $q_{\scriptscriptstyle\mathrm{FSDP}}$ varies systematically with both the droplet density and $T$. 
$q_{\scriptscriptstyle\mathrm{FSDP}}(\rho_c)$ isotherms follow an approximately linear relation, with a slope that does not vary strongly with $T$.
At low $T$, the overlap of the data at lower densities ($\rho_c \lesssim 1.03$~g/cm$^3$) indicates that droplets having the same core density have nearly the same $q_{\scriptscriptstyle\mathrm{FSDP}}$,
independently of $T$. 
The overall dependence on $T$ and $\rho_c$  shows that $q_{\scriptscriptstyle\mathrm{FSDP}}$ remains usefully correlated with the thermodynamic state throughout the supercooled regime.

The bulk TIP4P/2005 results clarify this connection. The bulk $q_{\scriptscriptstyle\mathrm{FSDP}}$ closely tracks the density along the different isotherms. In particular, the flattening of the pressure-density isotherms upon cooling, associated with the increase in $\kappa_T$, is also apparent in the $P$--$q_{\scriptscriptstyle\mathrm{FSDP}}$ isotherms. The nanodroplets show the same progression, although their $q_{\scriptscriptstyle\mathrm{FSDP}}$ values are displaced from the bulk curves at the same $\rho_c$ because $S_{\rm OO}(q)$ contains contributions from the entire droplet, including the denser subsurface region. Thus, $q_{\scriptscriptstyle\mathrm{FSDP}}$ provides a reciprocal-space density proxy for the EOS in both bulk water and nanodroplets.

The WAIL results extend these relationships to nanodroplets that undergo the LLPT previously identified in Ref.~\cite{Malek2025PRL}. At $T=210$~K, decreasing droplet size increases the Laplace pressure and drives the droplet core from LDL to HDL. The $P_L(R_1)$-$\rho_1$ EOS proxy obtained purely from the first minimum of $S_{\rm OO}(q)$ follows the pressure-density behavior from the LDL to the HDL region and is consistent with the bulk WAIL EOS. The representation in terms of $\rho_1$ is shifted toward higher density, although less so compared to TIP4P/2005, since the WAIL nanodroplets are larger. 
At the same time, the $P_L(R_1)$-$q_{\scriptscriptstyle\mathrm{FSDP}}$ EOS proxy  also closely corresponds to both the bulk and nanodroplet EOSs. Both proxies show that the LDL-to-HDL transformation previously identified in Ref.~\cite{Malek2025PRL} has a corresponding signature in $S_{\rm OO}(q)$.

A further feature of the WAIL results is that the separation in density between the LDL and HDL states is accompanied by a corresponding separation in $q_{\scriptscriptstyle\mathrm{FSDP}}$. This gap remains apparent even though the nanodroplet pressure-density isotherm is not perfectly flat across the transition. In Ref.~\cite{Malek2025PRL}, droplets were observed to traverse intermediate densities during their transformation from low to high core density. However, the available data do not exclude the existence of  nanodroplets (possibly with highly fluctuating core states) with average densities falling within the apparent gap. Determining whether densities within this gap correspond to equilibrium states of finite droplets requires further investigation.

The use of a single effective radius does not, however, resolve the radial density inhomogeneity of the droplets at low $T$. One may consider extracting additional information from multiple low-$q$ minima of $S_{\rm OO}(q)$ by using a core-shell, or similar, form factor. Further work is required to determine whether such an approach can provide independent information about the core and subsurface regions beyond that contained in $R_1$. Experimentally, a possible additional complication arises from polydispersity; a distribution of droplet sizes will average the form factors of droplets with different radii and broaden the low-$q$ features from which $R_1$ is obtained. The effect of polydispersity may therefore need to be included when applying this procedure to nanodroplet scattering measurements.

%\red {[Include or not?]} 
In summary, the first minimum and the location of the FSDP provide complementary information from different regions of $S_{\rm OO}(q)$. The first minimum provides a droplet radius from which the Laplace pressure can be determined and density approximated (with independent knowledge of $N_d$), whereas the FSDP probes local molecular correlations and tracks changes in density and pressure. For WAIL, the FSDP also provides a reciprocal-space signature of the LDL-to-HDL transformation. Together, these results show that aspects of the EOS of supercooled water nanodroplets can be examined through knowledge of $S_{\rm OO}(q)$.
%\red{The first minimum and the FSDP provide complementary information from different regions of $S(q)$. The first minimum provides a global droplet length scale from which the Laplace pressure can be determined, whereas the FSDP probes local molecular correlations and tracks changes in density and pressure. For WAIL, the FSDP also provides a reciprocal-space signature of the LDL-to-HDL transformation. Together, these results show that global thermodynamic properties and local structural changes of supercooled water nanodroplets can be examined within the same reciprocal-space description.}

\begin{acknowledgments}
We thank Foivos Perakis and Claudiu Stan for encouraging discussions.
Financial support was provided by the Natural Sciences and Engineering Research Council of Canada (NSERC) for S.M.A.M. (grant numbers RGPIN-2026-04360 and DGECR-2026-00310), P.H.P. (RGPIN-2024-04477), and I.S.-V. (RGPIN-2023-05916).
We thank the Digital Research Alliance of Canada and ACENET for computational resources.

\end{acknowledgments}

\section*{Author Declarations}

\subsection*{Conflict of Interest}
The authors have no conflicts to disclose.

\subsection*{Author Contributions}
\textbf{Shahrazad M. A. Malek:}
Conceptualization (equal); Formal analysis (equal); Writing -- original draft (lead); Writing -- review \& editing (equal).
\textbf{Ahmad M. Almudallal:} Formal analysis (supporting); Writing -- review \& editing (equal).
\textbf{Francesco Sciortino:} Formal analysis (supporting);  Writing -- review \& editing (equal).
\textbf{Peter H. Poole:} Formal analysis (supporting); Writing -- original draft (supporting); Writing -- review \& editing (equal).
\textbf{Ivan Saika-Voivod:} Conceptualization (equal); Formal analysis (equal); Writing -- original draft (supporting); Writing -- review \& editing (equal).

\section*{Data Availability}
The data that support the findings of this study are available from the corresponding author upon reasonable request.

\appendix

% \section{Uniform-Sphere Form Factor}
% \label{app:sphere}

% The form factor of a sphere of uniform density is

% \begin{equation}
% P(q)=
% \left[
% 3\frac{\sin(qR)-qR\cos(qR)}{(qR)^3}
% \right]^2.
% \label{eq:sphere_form_factor}
% \end{equation}

% The nonzero minima satisfy

\section{Calculation of the coherent x-ray scattering intensity}
\label{app:scattering-intensity}

\subsection{Intensity and partial structure factors}
\label{app:intensity}

In the present work, we treat $I(q)$ as being equal to the scattering cross-section.
Following Soper~\cite{Soper2007}, we write the coherent x-ray
differential scattering cross-section per atom for a system
of $N$ water molecules ($3N$ atoms) as,
\begin{align}
I(q)
&=\frac{1}{3N}
\left\langle
\sum_{i=1}^{3N}\sum_{j=1}^{3N}
f_{i}(q) f_{j}(q)\, e^{-i\mathbf{q}\cdot
(\mathbf{r}_i-\mathbf{r}_j)}
\right\rangle
\nonumber\\
&=
\frac{1}{3N}
\left\langle
\left| f_{\mathrm O}(q) \sum_{i=1}^{N} e^{-i\mathbf{q}\cdot\mathbf{r}_i^{\mathrm O}}
+ f_{\mathrm H}(q) \sum_{j=1}^{2N} e^{-i\mathbf{q}\cdot\mathbf{r}_j^{\mathrm H}}
\right|^2
\right\rangle,
\label{eq:app-cross-section}
\end{align}
where $f_i(q)$ is the x-ray scattering factor of atom $i$
(Sec.~\ref{app:form-factors}), $\mathbf r_i^{\mathrm O}$ and
$\mathbf r_j^{\mathrm H}$ are the positions of oxygen and
hydrogen atoms, and $\langle\cdots\rangle$ denotes an average
over configurations and over scattering vectors $\mathbf q$
of magnitude $q$.
For a pair of atoms separated by $r_{ij}=|\mathbf r_i-\mathbf r_j|$,
the average over the directions of $\mathbf q$ gives
$\langle e^{-i\mathbf{q}\cdot(\mathbf{r}_i-\mathbf{r}_j)}\rangle
=\sin(qr_{ij})/(qr_{ij})$, which is real, so that the O--H and H--O
cross terms in Eq.~(\ref{eq:app-cross-section}) are equal.
Hence,
\begin{align}
3NI(q)
={}&
f_{\mathrm O}^{2}(q)
\left\langle
\sum_{i=1}^{N}\sum_{j=1}^{N}
e^{-i\mathbf{q}\cdot
(\mathbf{r}_i^{\mathrm O}-\mathbf{r}_j^{\mathrm O})}
\right\rangle
\nonumber\\
&+
2f_{\mathrm O}(q)f_{\mathrm H}(q)
\left\langle
\sum_{i=1}^{N}\sum_{j=1}^{2N}
e^{-i\mathbf{q}\cdot
(\mathbf{r}_i^{\mathrm O}-\mathbf{r}_j^{\mathrm H})}
\right\rangle
\nonumber\\
&+
f_{\mathrm H}^{2}(q)
\left\langle
\sum_{i=1}^{2N}\sum_{j=1}^{2N}
e^{-i\mathbf{q}\cdot
(\mathbf{r}_i^{\mathrm H}-\mathbf{r}_j^{\mathrm H})}
\right\rangle.
\label{eq:app-intensity-expanded}
\end{align}

\begin{figure}[!t]
\centering
\includegraphics[
    width=0.9\columnwidth,
    height=0.25\textheight,
    keepaspectratio
]{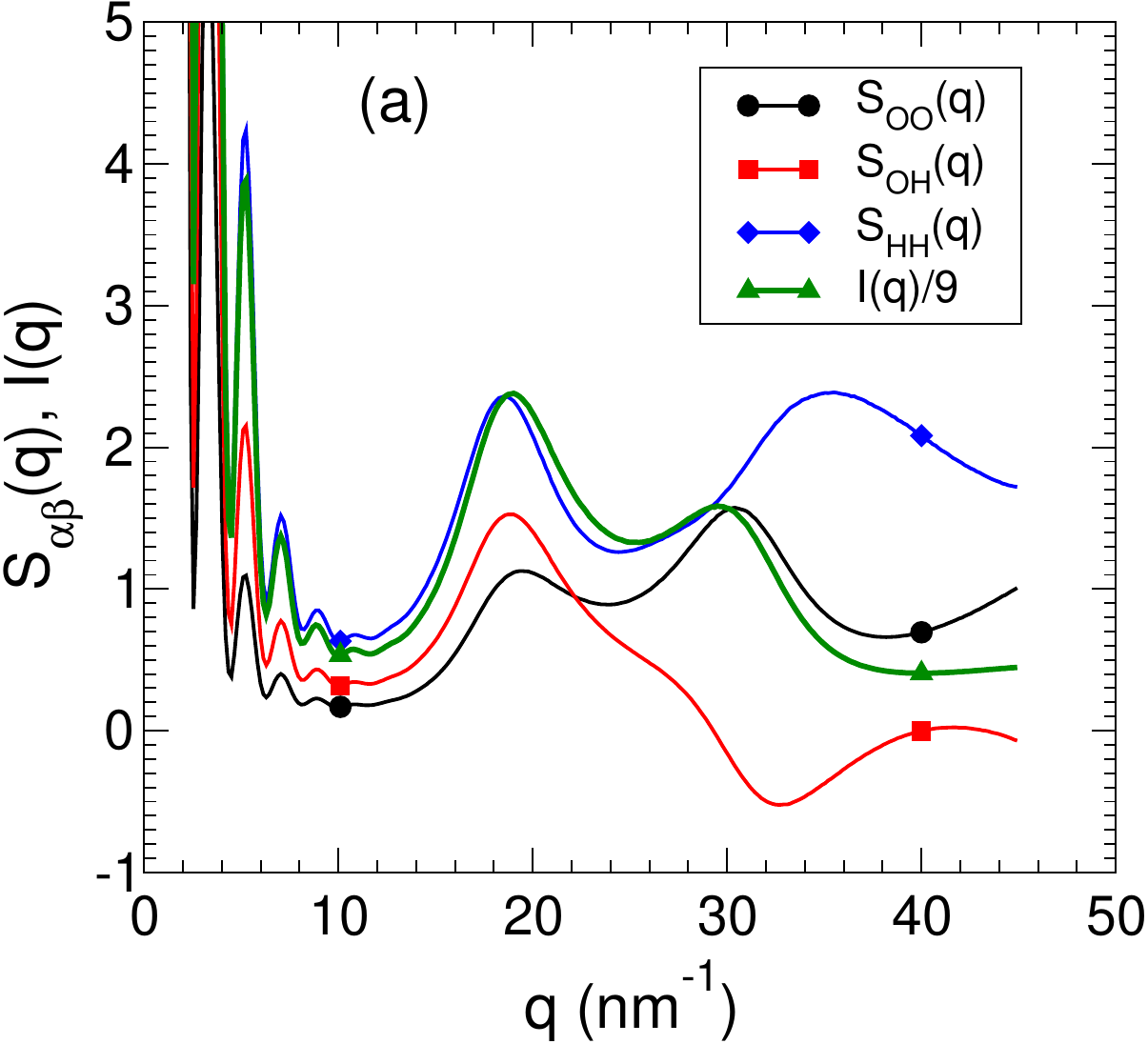}

\hspace*{0.12\columnwidth}%
\includegraphics[
    width=0.9\columnwidth,
    height=0.25\textheight,
    keepaspectratio
]{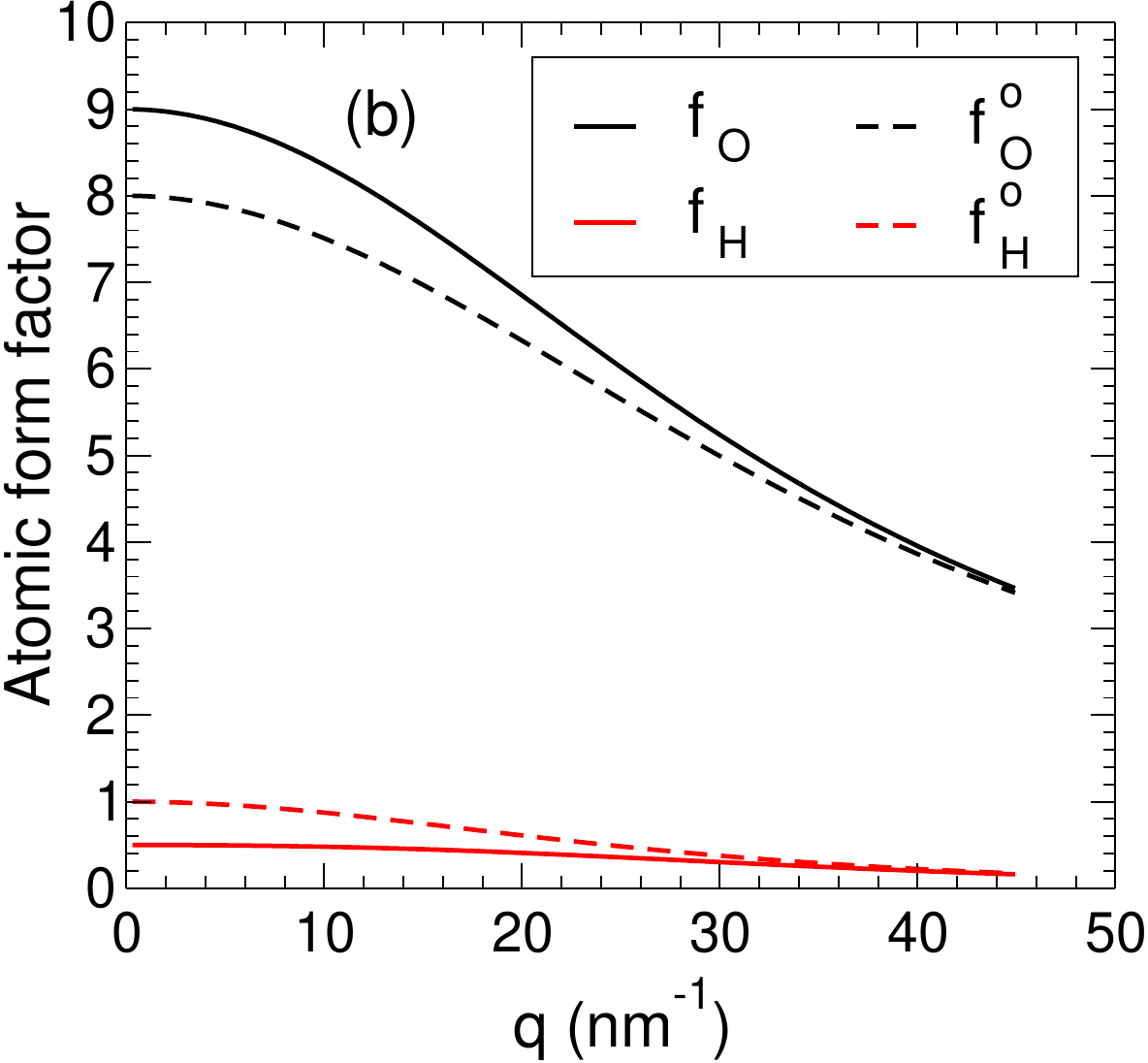}
\hspace{0.04\textwidth}
\caption{
(a) Partial structure factors $S_{\mathrm{OO}}(q)$, $S_{\mathrm{OH}}(q)$, and $S_{\mathrm{HH}}(q)$ for $\mathrm{O}$--$\mathrm{O}$, $\mathrm{O}$--$\mathrm{H}$, and $\mathrm{H}$--$\mathrm{H}$ correlations, respectively, together with the coherent x-ray scattering intensity $I(q)/9$.
(b) Modified atomic scattering factors $f_{\mathrm{O}}(q)$ and $f_{\mathrm{H}}(q)$ and the corresponding neutral-atom form factors $f_{\mathrm{O}}^{\circ}(q)$ and $f_{\mathrm{H}}^{\circ}(q)$.
All results are for a TIP4P/2005 water nanodroplet containing $N=776$ molecules at $T=200\,\mathrm{K}$.
}
\label{fig:appendix0}
\end{figure}

We define partial structure factors normalized per molecule
(a factor of 3 larger than the partial structure factors of
Hansen and McDonald~\cite{HANSEN_AND_MCDONALD}, which are
normalized by the total number of atoms),
\begin{align}
S_{\mathrm{OO}}(q)
&=
\frac{1}{N}
\left\langle
\sum_{i=1}^{N}\sum_{j=1}^{N}
e^{-i\mathbf{q}\cdot
(\mathbf{r}_i^{\mathrm O}-\mathbf{r}_j^{\mathrm O})}
\right\rangle,
\label{eq:app-soo}
\\
S_{\mathrm{OH}}(q)
&=
\frac{1}{N}
\left\langle
\sum_{i=1}^{N}\sum_{j=1}^{2N}
e^{-i\mathbf{q}\cdot
(\mathbf{r}_i^{\mathrm O}-\mathbf{r}_j^{\mathrm H})}
\right\rangle,
\label{eq:app-soh}
\\
S_{\mathrm{HH}}(q)
&=
\frac{1}{N}
\left\langle
\sum_{i=1}^{2N}\sum_{j=1}^{2N}
e^{-i\mathbf{q}\cdot
(\mathbf{r}_i^{\mathrm H}-\mathbf{r}_j^{\mathrm H})}
\right\rangle,
\label{eq:app-shh}
\end{align}
so that $S_{\mathrm{OO}}$ is identical to Eq.~(\ref{eq:Sq_OO}),
and,
\begin{equation}
3 I(q) =
f_{\mathrm O}^{2}S_{\mathrm{OO}}
+2f_{\mathrm O}f_{\mathrm H}S_{\mathrm{OH}}
+f_{\mathrm H}^{2}S_{\mathrm{HH}},
\label{eq:app-intensity-partials}
\end{equation}
where here and below we suppress the $q$ dependence of the
scattering factors and structure factors when no ambiguity arises.
The partial structure factors in
Eqs.~(\ref{eq:app-soo})--(\ref{eq:app-shh}) include the
self terms ($i=j$), the intramolecular O--H and H--H pairs, and
the intermolecular pairs. As $q\rightarrow\infty$ only the self
terms survive, so that
$S_{\mathrm{OO}} \rightarrow 1$,
$S_{\mathrm{OH}} \rightarrow 0$, and
$S_{\mathrm{HH}} \rightarrow 2$.
The three partial structure factors and $I(q)$ for a
TIP4P/2005 droplet are shown in Fig.~\ref{fig:appendix0}(a).

\subsection{Atomic scattering factors}
\label{app:form-factors}

The independent-atom x-ray scattering factors of neutral oxygen
and hydrogen are calculated using the six-Gaussian representation
of Su and Coppens~\cite{Su1997},
\begin{equation}
f_{\alpha}^{\circ}(q)
=
\sum_{n=1}^{6}
a_{\alpha n}
\exp\left[
-b_{\alpha n}
\left(\frac{q}{4\pi}\right)^2
\right],
\qquad
\alpha=\mathrm O,\mathrm H,
\label{eq:app-form-factor}
\end{equation}
where $q$ is expressed in inverse angstroms, so that
$q/(4\pi)=s=\sin\theta/\lambda$, where $\lambda$ is the wavelength of incident radiation and $\theta$ is the Bragg angle as used in Ref.~\cite{Su1997}. [When $q$ is expressed in inverse
nanometers, $q/(4\pi)$ is replaced by $q/(40\pi)$.] Su and Coppens
give separate coefficient sets $\{a_{\alpha n}, b_{\alpha n}\}$ for
$s<2$~\AA$^{-1}$, $2\le s<4$~\AA$^{-1}$, and
$4\le s<6$~\AA$^{-1}$; the range of $q$ considered here lies
entirely within the first range of $s$.

The independent-atom scattering factors describe the electron
distributions of isolated neutral atoms. In a water molecule,
the redistribution of electronic charge associated with chemical
bonding modifies these distributions. Following
Sorenson \emph{et al.}~\cite{Sorenson2000} and
Soper~\cite{Soper2007}, we use the modified atomic scattering
factors,
\begin{equation}
f_{\alpha}(q)
=
\left[
1-
\frac{z_{\alpha}}{f_{\alpha}^{\circ}(0)}
\exp\left(-\frac{q^{2}}{2\delta_f^{2}}\right)
\right]
f_{\alpha}^{\circ}(q),
\label{eq:app-corrected-form-factor}
\end{equation}
where $f_{\alpha}^{\circ}(0)$ is the atomic number of species
$\alpha$ [$f_{\rm O}^{\circ}(0) = 8$, $f_{\rm H}^{\circ}(0) = 1$],
$z_{\alpha}$ is the charge transferred off atom $\alpha$ in units
of the elementary charge, and $\delta_f$ sets the range in $q$ over
which the correction acts. We use
$z_{\mathrm O}=-1$ and $z_{\mathrm H}=+0.5$, which satisfy
$z_{\mathrm O}+2z_{\mathrm H}=0$ and correspond to the transfer of
0.5 electrons from each hydrogen to the oxygen, and
$\delta_f=2.2$~\AA$^{-1}$ ($22$~nm$^{-1}$)~\cite{Sorenson2000,Soper2007}.
The correction is largest at small $q$, where
$f_{\mathrm O}(0)=9$ and $f_{\mathrm H}(0)=0.5$, and vanishes at
large $q$ [Fig.~\ref{fig:appendix0}(b)].
Skinner \emph{et al.}~\cite{Skinner2013} used the same functional
form and charges with $\delta_f = 2.0$ (quoted in units of
\AA$^{-2}$), while Mariedahl \emph{et al.}~\cite{Mariedahl2018}
wrote the exponent as $-q^2/2\beta$ with
$\beta=2.0$~\AA$^{-2}$, i.e., $\delta_f=\sqrt{2}$~\AA$^{-1}$.
Using $\delta_f = 2.0$~\AA$^{-1}$ instead of 2.2~\AA$^{-1}$
changes $I(q)$ by less than 2\% for $q \le 44$~nm$^{-1}$ and the
shift in the positions of its extrema is negligible.

For TIP4P/2005, the massless M site does not represent an
additional atom and therefore does not contribute a scattering
amplitude; $I(q)$ is determined by the oxygen and hydrogen
positions through Eq.~(\ref{eq:app-intensity-partials}).

\subsection{Total structure factor and intermolecular partial structure factors}
\label{app:inter}

Separating the self terms ($i=j$) from the distinct terms
($i\neq j$) in Eqs.~(\ref{eq:app-soo})--(\ref{eq:app-shh}),
we write
$S_{\mathrm{OO}} = 1 + D_{\mathrm{OO}}$,
$S_{\mathrm{OH}} = D_{\mathrm{OH}}$, and
$S_{\mathrm{HH}} = 2 + D_{\mathrm{HH}}$,
where $D_{\alpha\beta}(q)$ denotes the sum over distinct pairs
divided by $N$. For a rigid water model with intramolecular
separations $r_{\mathrm{OH}}$ and $r_{\mathrm{HH}}$, the
intramolecular pairs contribute $2\,{\rm sinc}(qr_{\mathrm{OH}})$ to
$D_{\mathrm{OH}}$ and $2\,{\rm sinc}(qr_{\mathrm{HH}})$ to
$D_{\mathrm{HH}}$, where ${\rm sinc}(x)=\sin(x)/x$; for TIP4P/2005,
$r_{\rm OH}=0.09572$~nm and $r_{\rm HH}=0.15139$~nm.
Equation~(\ref{eq:app-intensity-partials}) can then be written as,
\begin{equation}
I(q) = \frac{1}{3}C(q) + I_{\rm inter}(q),
\label{eq:app-mol-inter}
\end{equation}
where,
\begin{align}
C(q) ={}& f_{\mathrm O}^{2} + 2 f_{\mathrm H}^{2}
+ 4 f_{\mathrm O} f_{\mathrm H}\, {\rm sinc}(qr_{\mathrm{OH}})
\nonumber\\
&+ 2 f_{\mathrm H}^{2}\, {\rm sinc}(qr_{\mathrm{HH}})
\label{eq:app-molFF}
\end{align}
is the molecular form factor, i.e., the scattering from a single
isolated molecule, comprising the atomic self scattering and the
intramolecular O--H and H--H interference terms, and
$I_{\rm inter}(q)$ contains the intermolecular correlations only.

\begin{figure}[!t]
\centering
\includegraphics[
    width=0.9\columnwidth,
    height=0.25\textheight,
    keepaspectratio
]{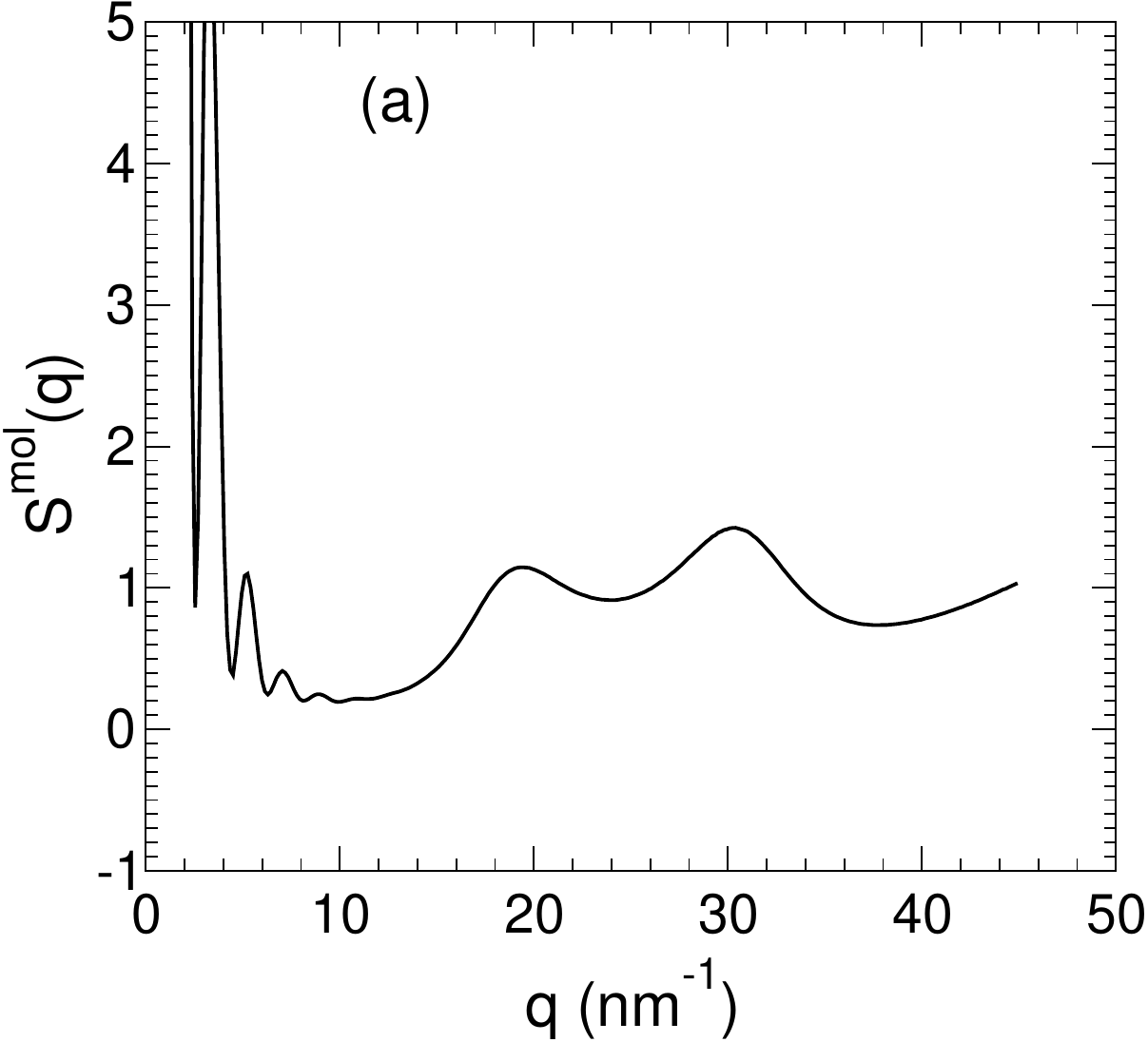}

\includegraphics[
    width=0.9\columnwidth,
    height=0.25\textheight,
    keepaspectratio
]{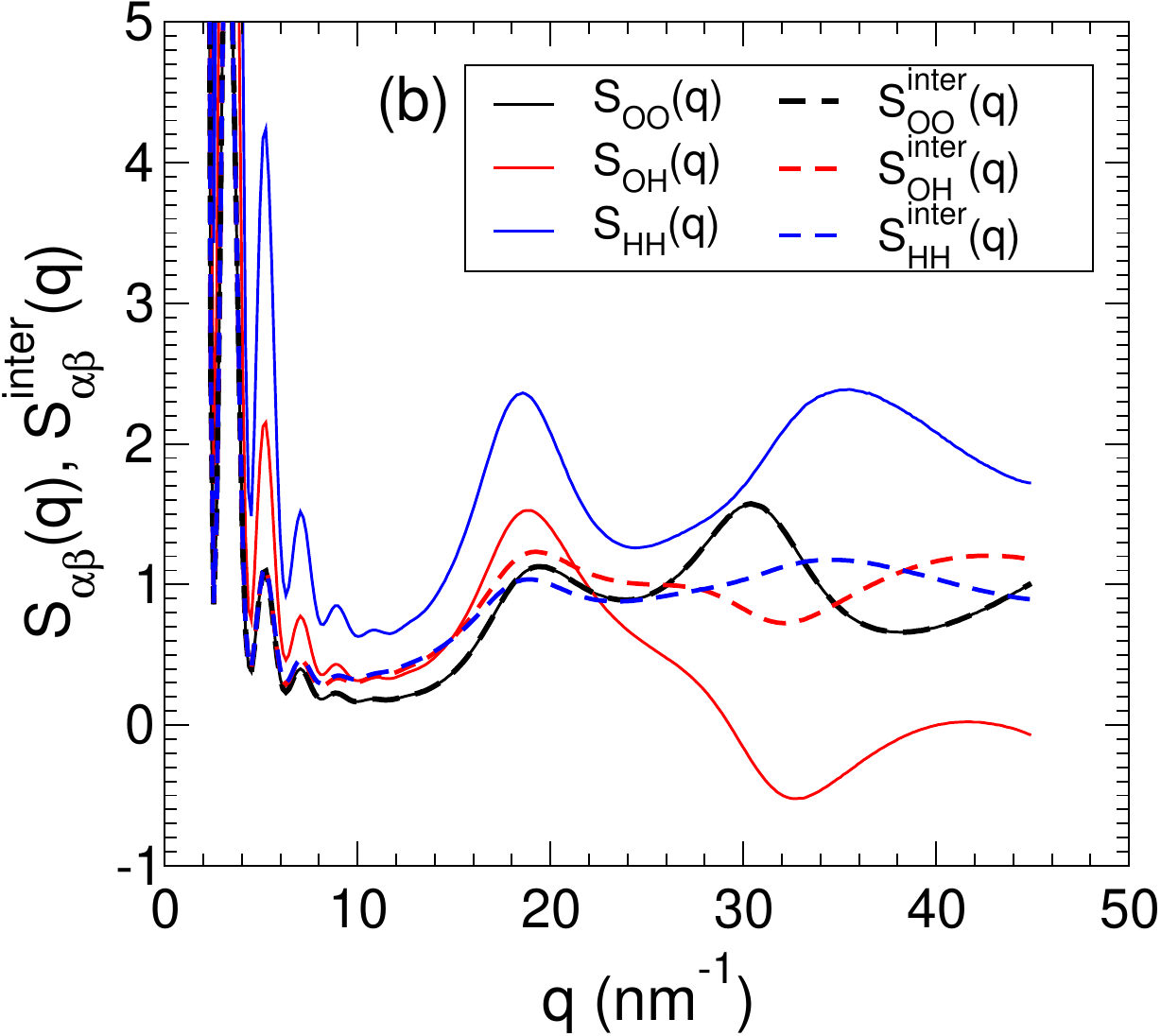}

\caption{(a) Molecular structure factor $S^{\mathrm{mol}}(q)$ calculated as a weighted sum of the intermolecular partial structure factors using $q$-dependent atomic scattering factors.
(b) Partial structure factors $S_{\alpha\beta}(q)$ (solid curves) and their intermolecular counterparts $S_{\alpha\beta}^{\mathrm{inter}}(q)$ (dashed curves). The black, red, and blue curves correspond to $\mathrm{O}$–$\mathrm{O}$, $\mathrm{O}$–$\mathrm{H}$, and $\mathrm{H}$–$\mathrm{H}$ correlations, respectively.
}
\label{fig:appendix10}
\end{figure}

Following Skinner \emph{et al.}~\cite{Skinner2013} and
Mariedahl \emph{et al.}~\cite{Mariedahl2018}, experimental studies
subtract $C(q)$ from the measured intensity and define a
molecular structure factor $S^{\rm mol}(q)$ through,
\begin{equation}
I_{\rm inter}(q) = {\rm WF}(q) \left[ S^{\rm mol}(q) -1 \right],
\label{eq:app-Smol}
\end{equation}
where,
\begin{equation}
{\rm WF}(q) = \frac{1}{3}\left( f_{\mathrm O} + 2 f_{\mathrm H} \right)^2,
\label{eq:app-WF}
\end{equation}
the ``total weighting factor''~\cite{Skinner2013}, represents the
form factor for a molecule treated as a point.
[${\rm WF}$ in Eq.~(\ref{eq:app-WF}) is per atom; it equals $3B$
in the notation of Ref.~\citenum{Skinner2013} and one third of
${\rm WF}$ in the per-molecule notation of
Ref.~\citenum{Mariedahl2018}.]
$S^{\rm mol}(q)$ is in turn written as a weighted sum of
intermolecular partial structure factors
[Eq.~(8) of Ref.~\citenum{Skinner2013} and Eq.~(4) of
Ref.~\citenum{Mariedahl2018}],
\begin{equation}
S^{\rm mol}(q) - 1 = \sum_{\alpha\beta}
\omega_{\alpha\beta}(q)
\left[ S_{\alpha\beta}^{\rm inter}(q) - 1 \right],
\label{eq:app-S-inter}
\end{equation}
with the sum running over OO, OH, and HH, and the weighting factors,
\begin{align}
\omega_{\mathrm{OO}} &= \frac{f_{\mathrm O}^2}{(f_{\mathrm O}+2f_{\mathrm H})^2},
\nonumber\\
\omega_{\mathrm{OH}} &= \frac{4f_{\mathrm O}f_{\mathrm H}}{(f_{\mathrm O}+2f_{\mathrm H})^2},
\label{eq:app-weights}\\
\omega_{\mathrm{HH}} &= \frac{4f_{\mathrm H}^2}{(f_{\mathrm O}+2f_{\mathrm H})^2},
\nonumber
\end{align}
which sum to unity. If the $f_\alpha$ are replaced by their atomic
numbers, the weights become 0.64, 0.32, and 0.04.
Comparing Eqs.~(\ref{eq:app-intensity-partials}) and
(\ref{eq:app-mol-inter})--(\ref{eq:app-S-inter}) gives the
intermolecular partial structure factors in terms of ours,
\begin{align}
S_{\rm OO}^{\rm inter} &=  S_{\rm OO},
\nonumber \\
S_{\rm OH}^{\rm inter} &= 1 + \frac{1}{2} \left[ S_{\rm OH}
-2\, {\rm sinc}(q r_{\rm OH})\right],
\label{eq:app-inter}\\
S_{\rm HH}^{\rm inter} &= 1 + \frac{1}{4} \left[ S_{\rm HH}
-2 - 2\, {\rm sinc}(q r_{\rm HH})\right].
\nonumber
\end{align}
The $S^{\rm inter}_{\alpha\beta}$ approach 1 as
$q\rightarrow\infty$, contain no intramolecular correlations, and
do not depend on the atomic scattering factors. They may therefore
be compared directly with the experimentally derived partial
structure factors of Refs.~\citenum{Skinner2013} and
\citenum{Mariedahl2018}. In those works, $S_{\rm OO}$ is extracted
from the measured $S^{\rm mol}(q)$ using $S^{\rm inter}_{\rm OH}$
from neutron diffraction and the approximation
$S^{\rm inter}_{\rm HH}=1$, justified by the small value of
$\omega_{\rm HH}$.
We plot $S^{\rm mol}(q)$ in Fig.~\ref{fig:appendix10}(a) and the intermolecular partial structure factors in Fig.~\ref{fig:appendix10}(b).

\subsection{Relation to Faber--Ziman partial structure factors}
\label{app:faber-ziman}

For completeness, we relate our partial structure factors to the
Faber--Ziman partial structure factors~\cite{FaberZiman1965},
which retain the intramolecular correlations. In terms of the
distinct parts $D_{\alpha\beta}$ defined above,
\begin{equation}
S_{\alpha\beta}^{\rm FZ}(q) - 1 = \frac{D_{\alpha\beta}(q)}{n_\alpha n_\beta},
\label{eq:app-FZ-def}
\end{equation}
where $n_{\mathrm O}=1$ and $n_{\mathrm H}=2$ are the numbers of
oxygen and hydrogen atoms per molecule. For a bulk liquid with
molecular number density $\rho$, Eq.~(\ref{eq:app-FZ-def}) is
equivalent to the familiar form,
\begin{equation}
S_{\alpha\beta}^{\rm FZ}(q) - 1 =
\rho \int_0^\infty 4\pi r^2
\left[ g_{\alpha\beta}(r) - 1 \right]
\frac{\sin (qr)}{qr}\, dr,
\label{eq:app-FZ-g}
\end{equation}
where $g_{\alpha\beta}(r)$ is the partial pair distribution
function, including intramolecular pairs. Thus,
\begin{align}
S_{\mathrm{OO}}^{\rm FZ} &= S_{\mathrm{OO}},
\nonumber\\
S_{\mathrm{OH}}^{\rm FZ} &= 1 + \tfrac{1}{2} S_{\mathrm{OH}},
\label{eq:app-FZ}\\
S_{\mathrm{HH}}^{\rm FZ} &= 1 + \tfrac{1}{4}
\left( S_{\mathrm{HH}} - 2 \right),
\nonumber
\end{align}
so that
$S_{\rm OH}^{\rm inter} = S_{\rm OH}^{\rm FZ} - {\rm sinc}(q r_{\rm OH})$
and
$S_{\rm HH}^{\rm inter} = S_{\rm HH}^{\rm FZ} - \frac{1}{2}{\rm sinc}(q r_{\rm HH})$.
Subtracting only the self scattering,
${\rm FS}(q) = \frac{1}{3}( f_{\mathrm O}^{2} + 2 f_{\mathrm H}^{2})$,
from $I(q)$ defines a total structure factor that retains the
intramolecular correlations,
\begin{equation}
I(q) - {\rm FS}(q) = {\rm WF}(q)\left[S(q)-1\right],
\label{eq:app-total-S}
\end{equation}
with
\begin{equation}
S(q) - 1 = \sum_{\alpha\beta}
\omega_{\alpha\beta}(q)
\left[ S_{\alpha\beta}^{\rm FZ}(q) - 1 \right].
\label{eq:app-S-FZ}
\end{equation}

The factors $n_\alpha n_\beta$ in Eq.~(\ref{eq:app-FZ-def})
reflect our normalization per molecule, so that $\rho$ in
Eq.~(\ref{eq:app-FZ-g}) is the molecular number density. If instead the
atomic number density $3\rho$ is used, as is common when water is treated
as a mixture of atoms with concentrations $c_{\mathrm O}=1/3$
and $c_{\mathrm H}=2/3$~\cite{Soper2007}, every
$S^{\rm FZ}_{\alpha\beta}-1$, and hence $S-1$, is three times
larger, while the weights of Eq.~(\ref{eq:app-weights}) are
unchanged; $1+3[S(q)-1]$ is the structure factor in the
``atomic'' normalization of Ref.~\citenum{Skinner2013}. This factor
of 3 must be taken into account when comparing peak heights, or
when Fourier transforming a structure factor to obtain $g(r)$ and
coordination numbers.

\section{Results based on $I(q)$}
\label{app:Iqresults}

Here we present the figures based on $I(q)$ corresponding to figures in the main text presenting results based on $S_{\rm OO}(q)$.

% ============================================================
% FIGURE 1
% ============================================================

\begin{figure}[!t]
\centering
\includegraphics[width=0.9\columnwidth]{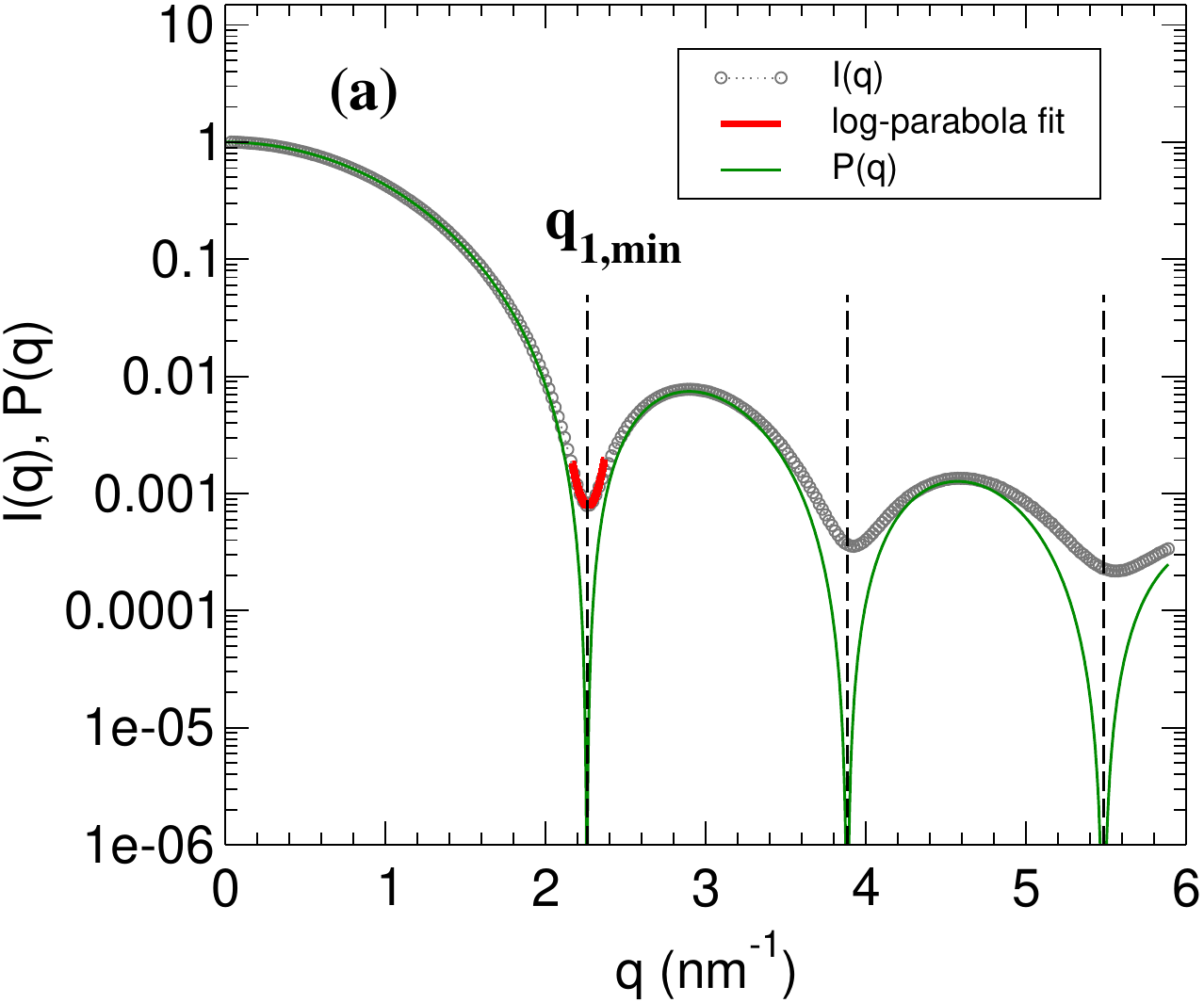}

\hspace*{0.035\columnwidth}%
\includegraphics[width=0.9\columnwidth]{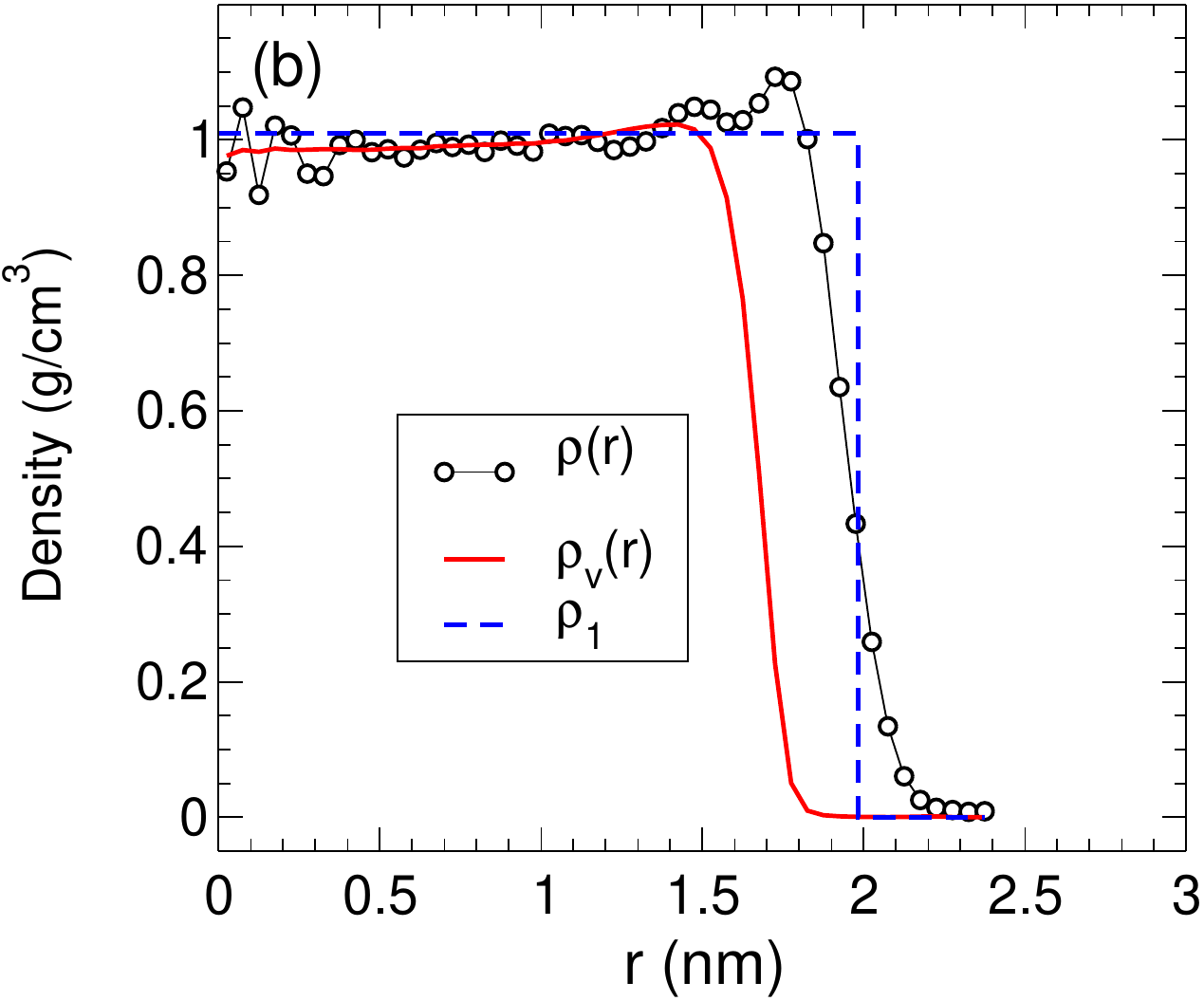}
\hspace{0.04\textwidth}
\caption{Compare with Fig.~\ref{fig:q1min}. Obtaining effective nanodroplet density.
(a) Coherent x-ray scattering intensity, $I(q)$, for a droplet with
$N=1100$ at $T=200$~K in the low-$q$ region. The region surrounding
the first minimum is fitted with a log-parabolic function, and the
minimum of the fit defines $q_{1,\min}$.
(b) Corresponding density profile $\rho(r)$, Voronoi cell-based density $\rho_v(r)$, and effective density $\rho_1$ obtained from $N_d$ and $q_{1,{\rm min}}$ (see Eqs.~(\ref{eq:R1}) and~(\ref{eq:rho1})). For this example,
$N_d=1100$,
$q_{1,{\rm min}}=2.267$~nm$^{-1}$,
$R_1=1.982$~nm,
and $\rho_1=1.009$~g/cm$^{3}$.
For comparison,
$\sqrt{5/3}R_g=\sqrt{5/3}\times1.54=1.988$~nm (where $R_g$ is the droplet's radius of gyration) and $\rho_c=0.983$~g/cm$^{3}$.
}
\label{fig:appendix1}
\end{figure}

% ============================================================
% FIGURE 2
% ============================================================

\begin{figure}[!t]
\centering
\includegraphics[width=0.9\columnwidth]{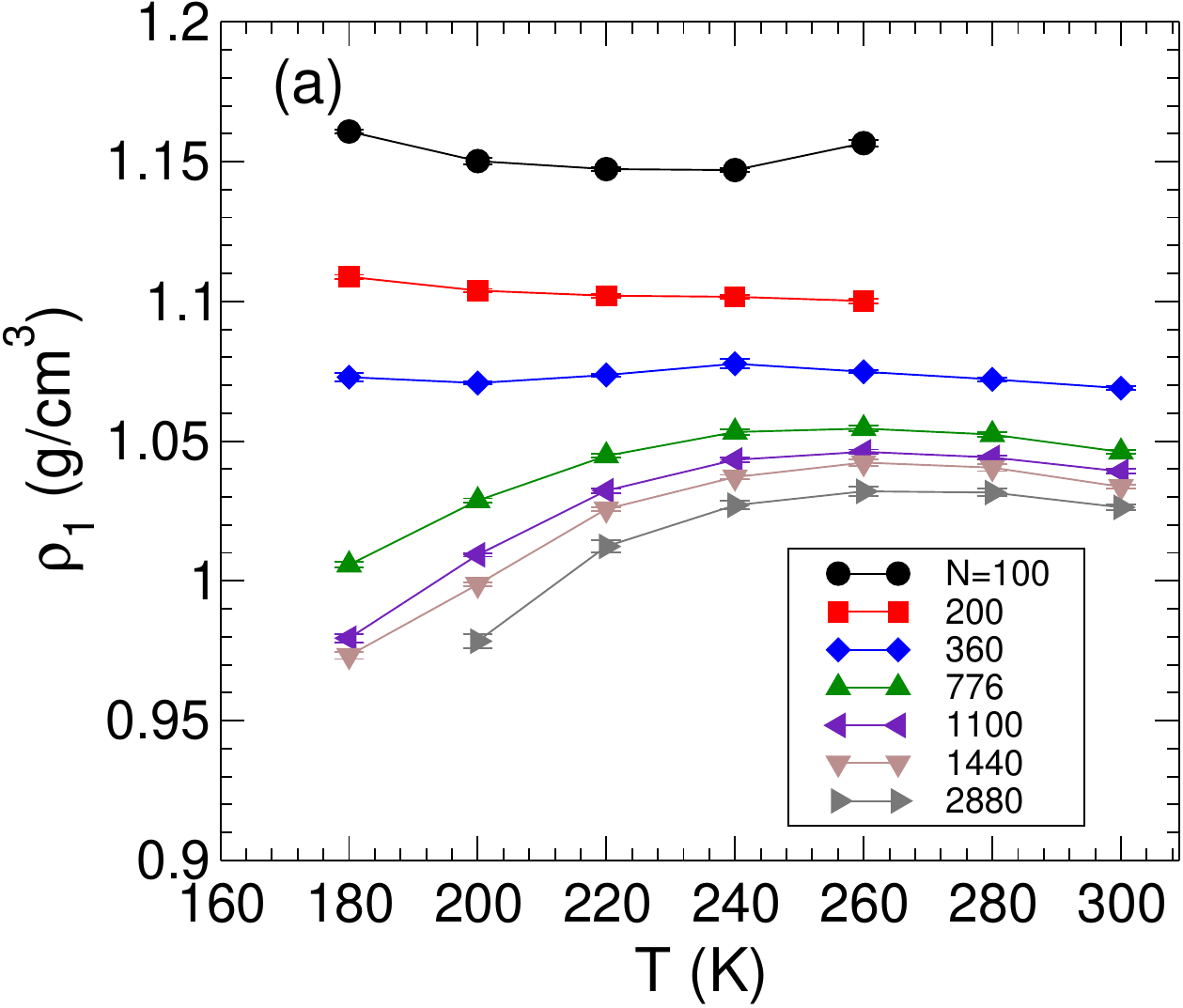}
\includegraphics[width=0.9\columnwidth]{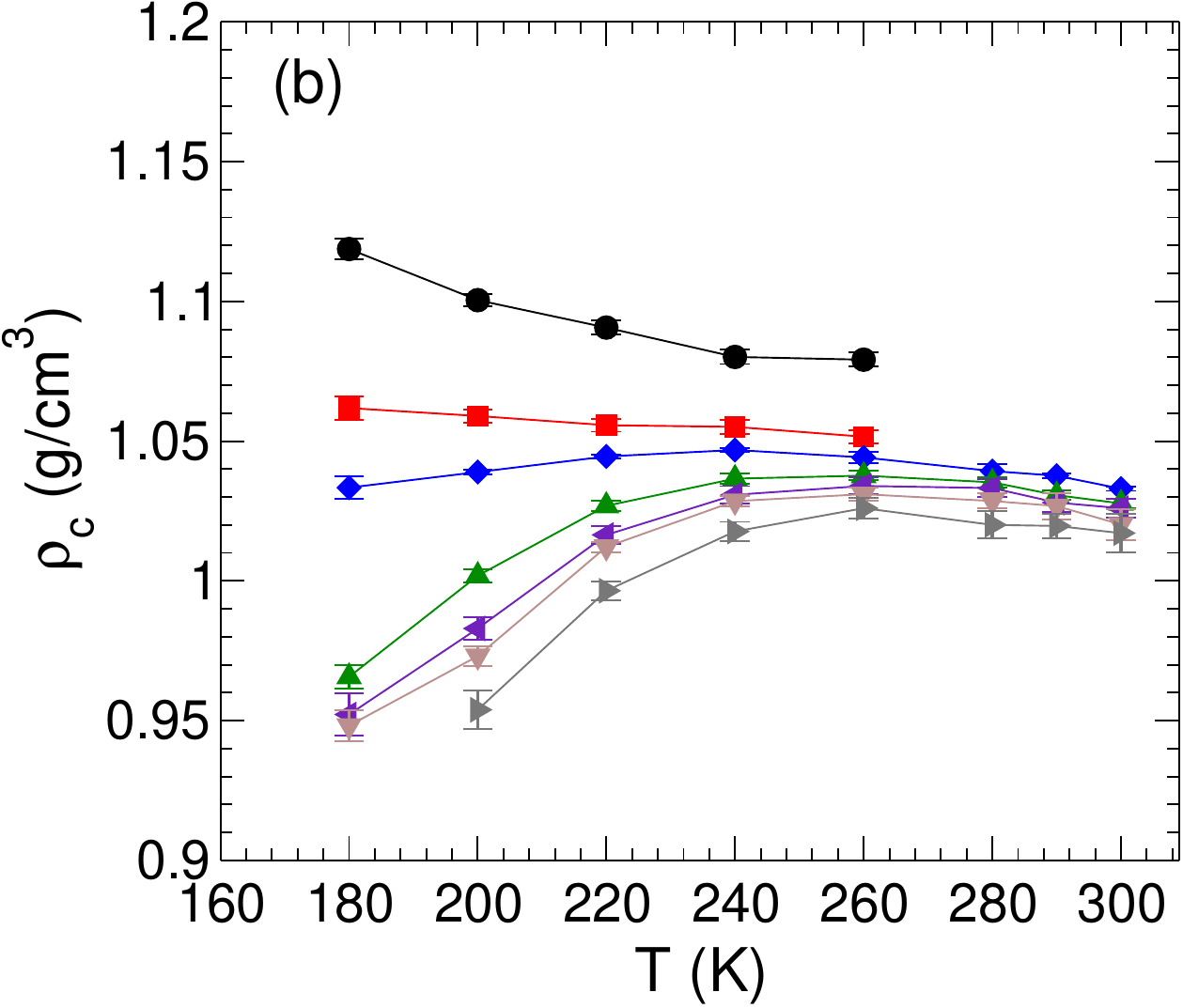}
\hspace{0.04\textwidth}
\includegraphics[width=0.9\columnwidth]{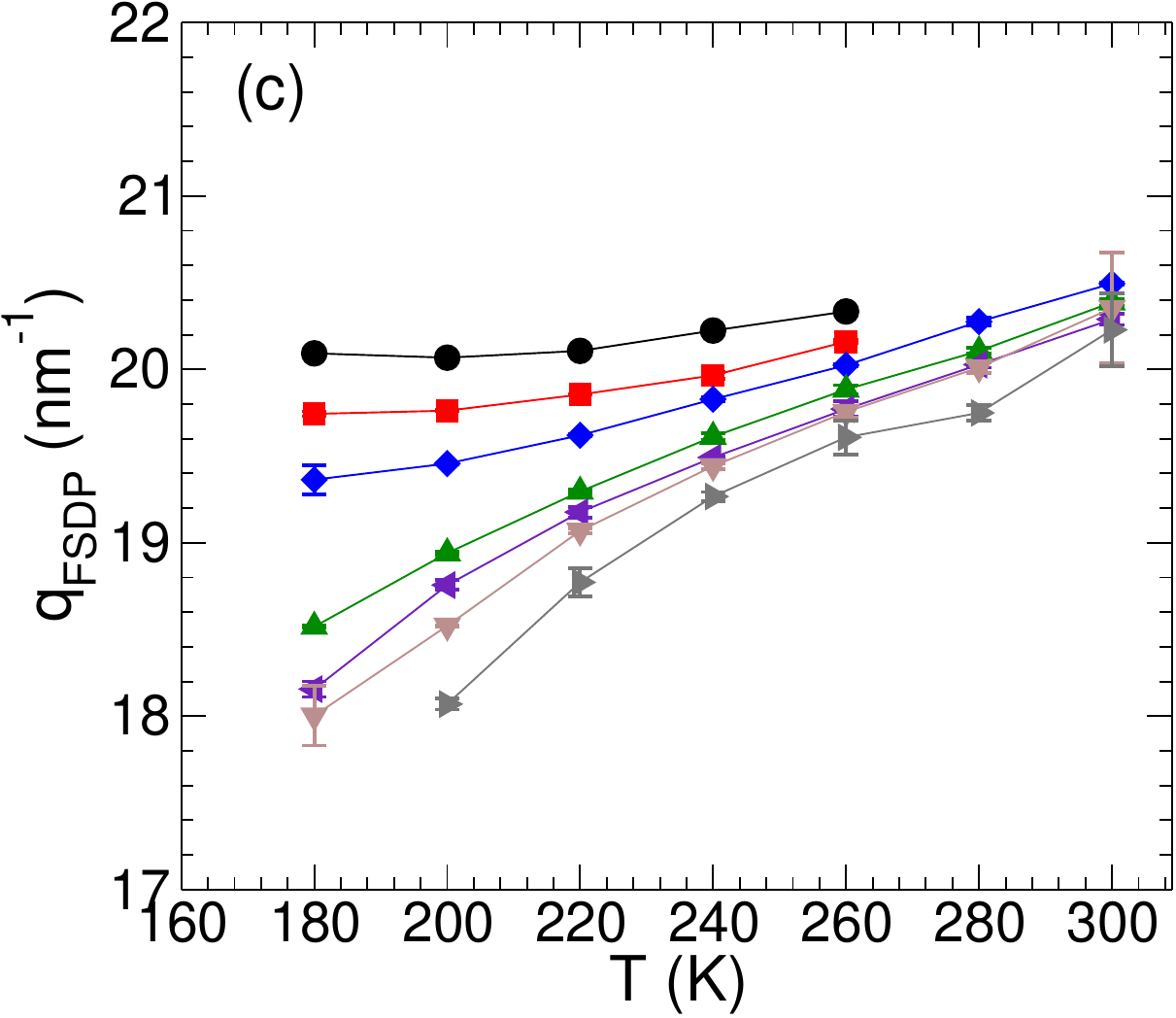}
\caption{Compare with Fig.~\ref{fig:rho}. Temperature dependence of (a) the effective uniform droplet
density, $\rho_1$, obtained from Eq.~(\ref{eq:rho1}) using the radius
$R_1$ determined from the first minimum of $I(q)$, (b) the core
density, $\rho_c$, reported previously in Ref.~\cite{Malek2018NC},
and (c) the position of the first sharp diffraction peak,
$q_{\scriptscriptstyle\mathrm{FSDP}}$, determined from $I(q)$.}
\label{fig:appendix2}
\end{figure}

% ============================================================
% FIGURE 4
% ============================================================

\begin{figure*}[!t]
\centering
\includegraphics[width=0.95\textwidth]{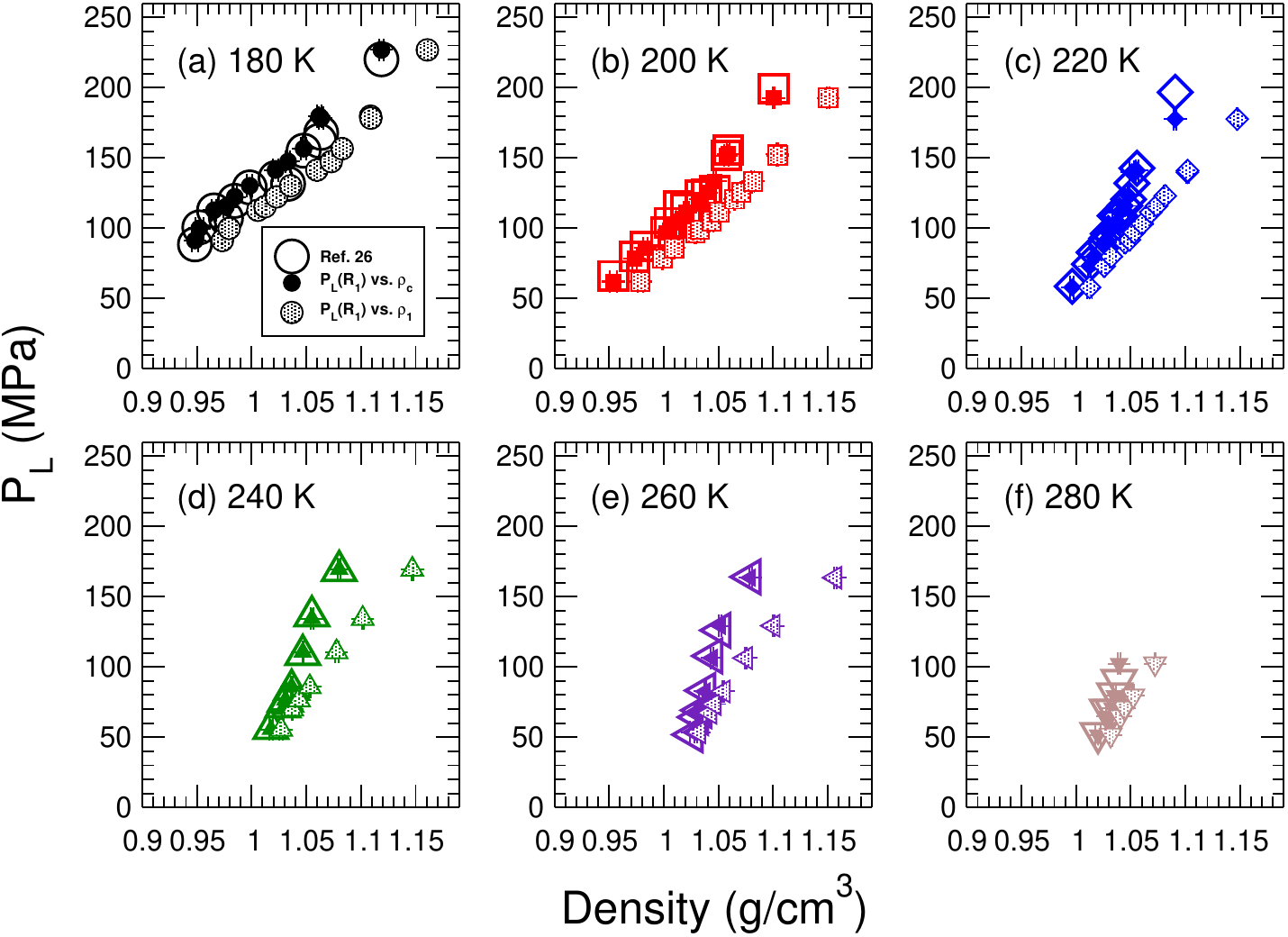}
\caption{Compare with Fig.~\ref{fig:EOS}. Pressure-density isotherms for TIP4P/2005 water nanodroplets.
Large open symbols show the Laplace pressure, $P_L$, obtained from the pressure tensor as a function of the core density, $\rho_c$, as reported previously in Ref.~\cite{Malek2018NC}. Small filled symbols show
$P_L(R_1)$ calculated from Eq.~(\ref{eq:laplace}) using the radius
obtained from the first minimum of $I(q)$, plotted against the same $\rho_c$. Shaded symbols show the same $P_L(R_1)$ values
plotted against the effective uniform density, $\rho_1$, obtained from
Eq.~(\ref{eq:rho1}).}
\label{fig:appendix4}
\end{figure*}

% ============================================================
% FIGURE 5
% ============================================================

\begin{figure}[!t]
\centering
\includegraphics[width=0.9\columnwidth]{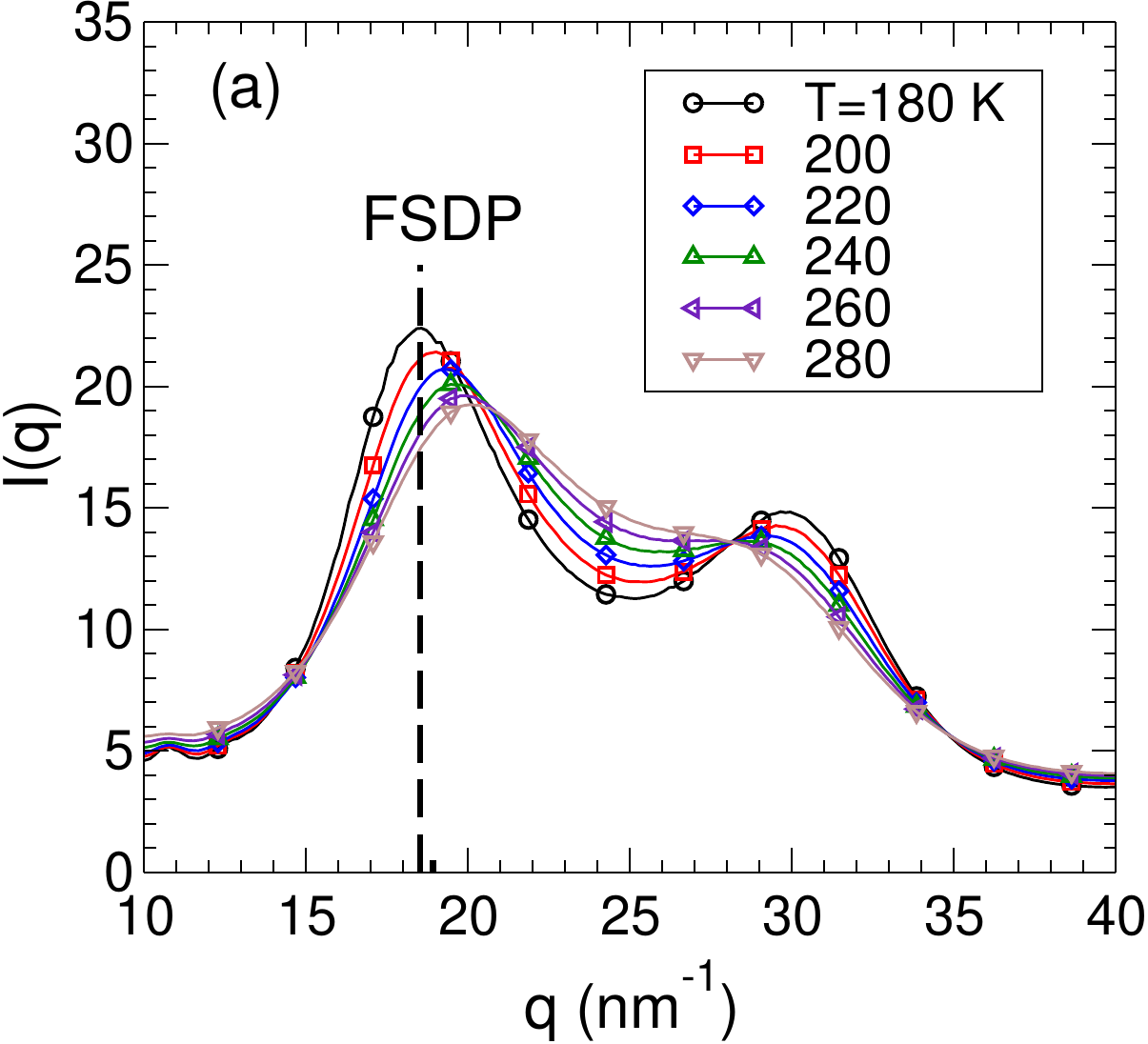}
\includegraphics[width=0.9\columnwidth]{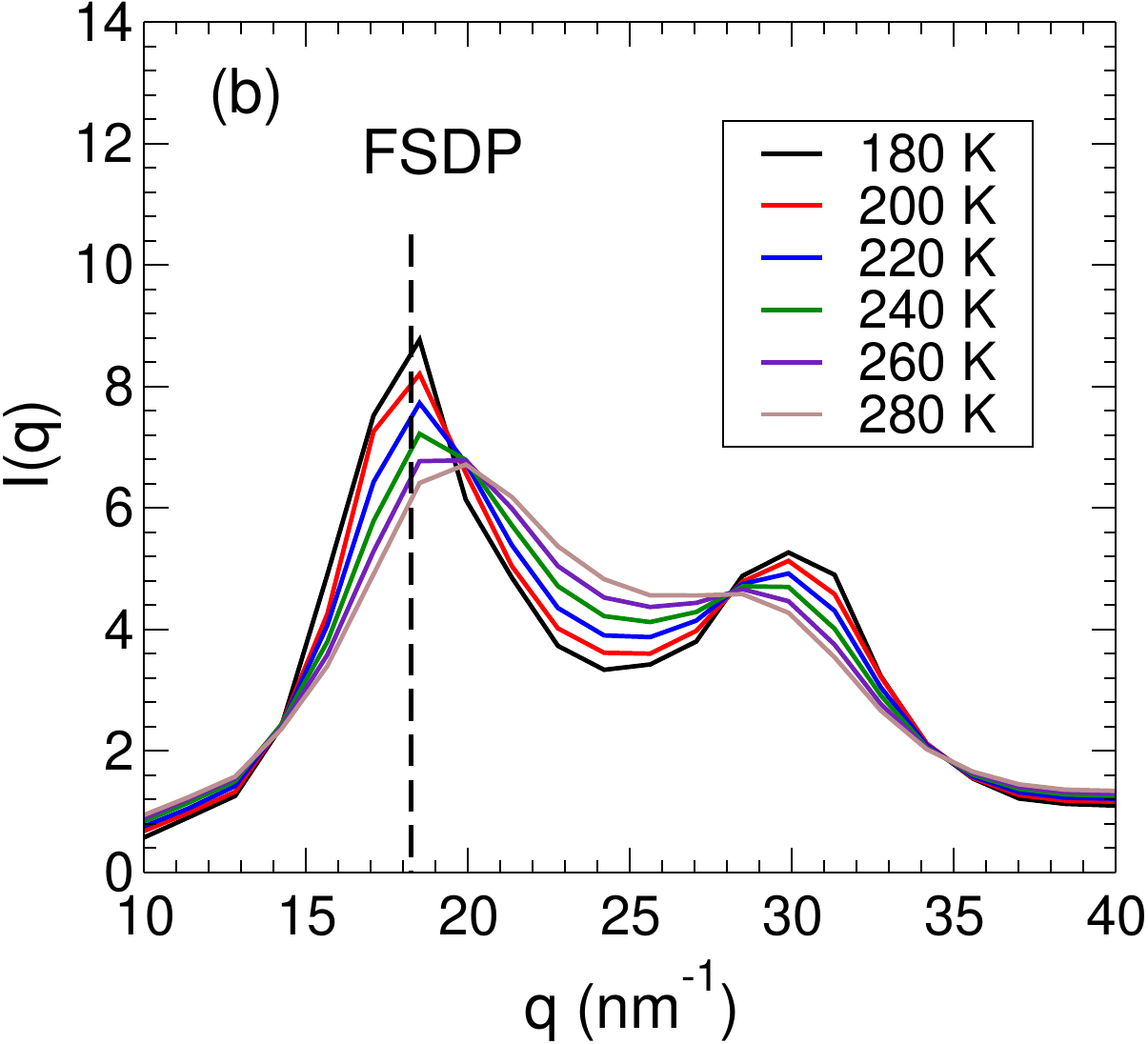}
\caption{Compare with Fig.~\ref{fig:SQ_OO}. Coherent x-ray scattering intensity, $I(q)$, in the high-$q$
region for (a) a droplet with $N=776$ water molecules and
(b) bulk water at a density of $\rho=1.002$~g/cm$^3$.
The vertical dashed lines indicate the FSDP positions at $T=180$~K.}
\label{fig:appendix5}
\end{figure}

% ============================================================
% FIGURE 6
% ============================================================

\begin{figure}[!t]
\centering
\includegraphics[width=0.9\columnwidth]{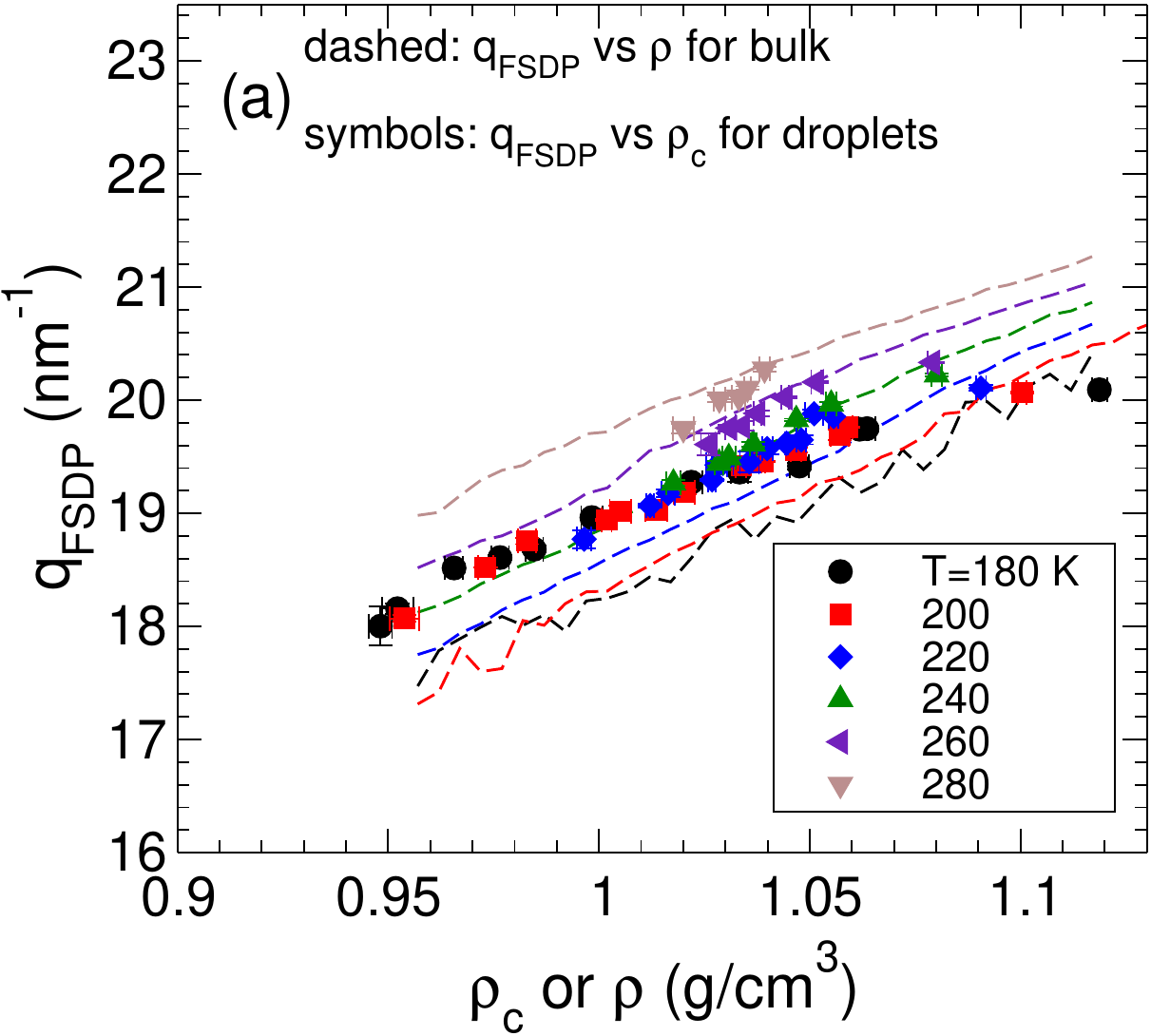}
\includegraphics[width=0.9\columnwidth]{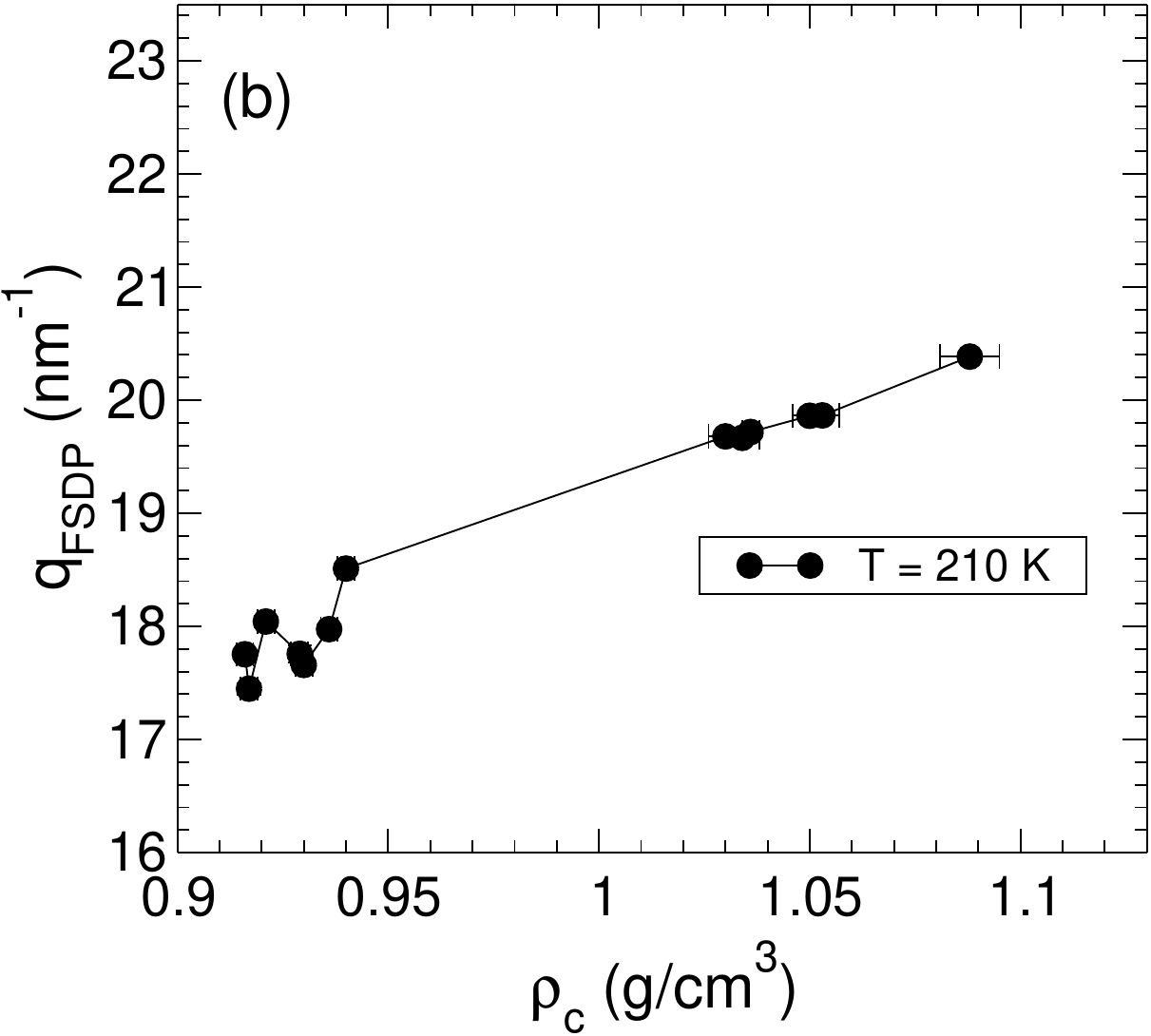}
\caption{Compare with Fig.~\ref{fig:qFSDP_rhoc}. 
Position of the first sharp diffraction peak,
$q_{\scriptscriptstyle\mathrm{FSDP}}$, determined from $I(q)$ as a function of the droplet core density, $\rho_c$, for (a) TIP4P/2005, where symbols show the nanodroplet results,
while dashed curves show the corresponding bulk results, and for (b) WAIL nanodroplets at 210~K.}
\label{fig:appendix6}
\end{figure}

% ============================================================
% FIGURE 7
% ============================================================

\begin{figure}[!t]
\centering
\includegraphics[width=0.9\columnwidth]{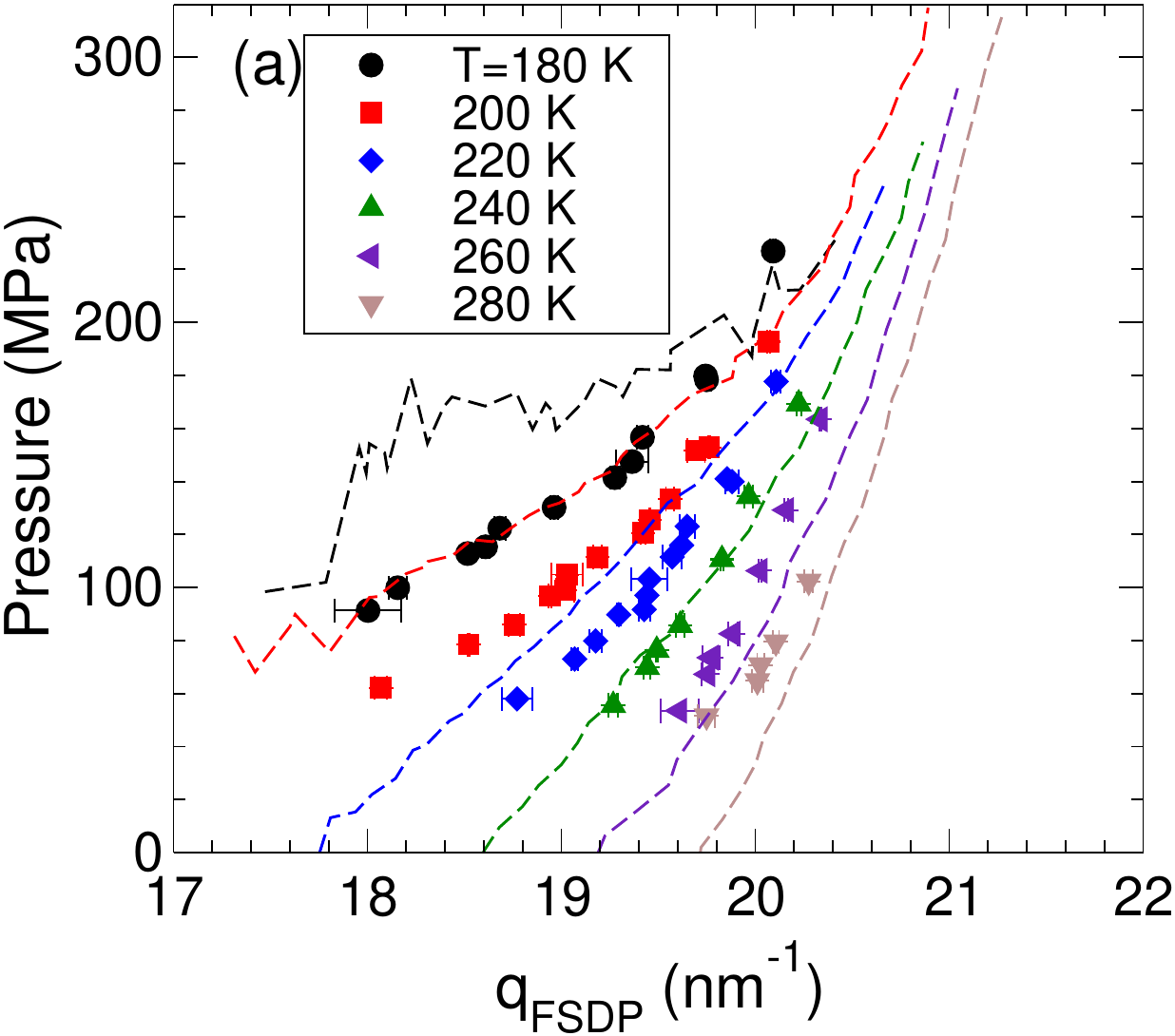}
\includegraphics[width=0.9\columnwidth]{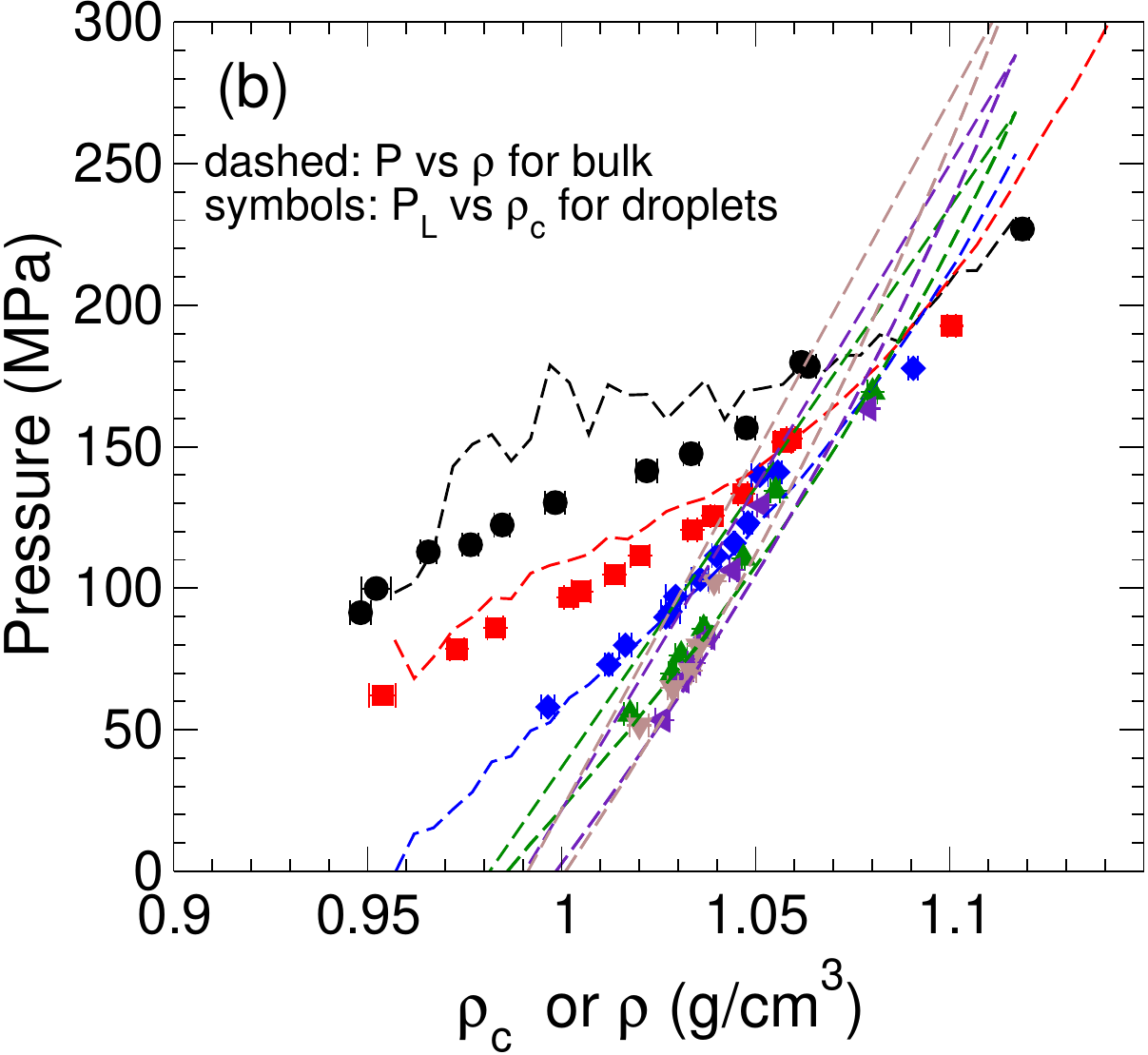}
\caption{Compare with Fig.~\ref{fig:PL_qFSDP}. TIP4P/2005 isotherms of the Laplace pressure: (a) $P_L(R_1)$, obtained using $I(q)$, as a function of $q_{\scriptscriptstyle\mathrm{FSDP}}$,
and (b) $P_L$, obtained from pressure tensor calculation, as a function of the core density $\rho_c$ (nanodroplet data are reproduced from Ref.~\cite{Malek2018NC}). In both panels symbols are for nanodroplets while dashed lines present results from bulk simulations.}
\label{fig:appendix7}
\end{figure}

% ============================================================
% FIGURE 8
% ============================================================

\begin{figure}[!t]
\centering
\includegraphics[width=0.9\columnwidth]{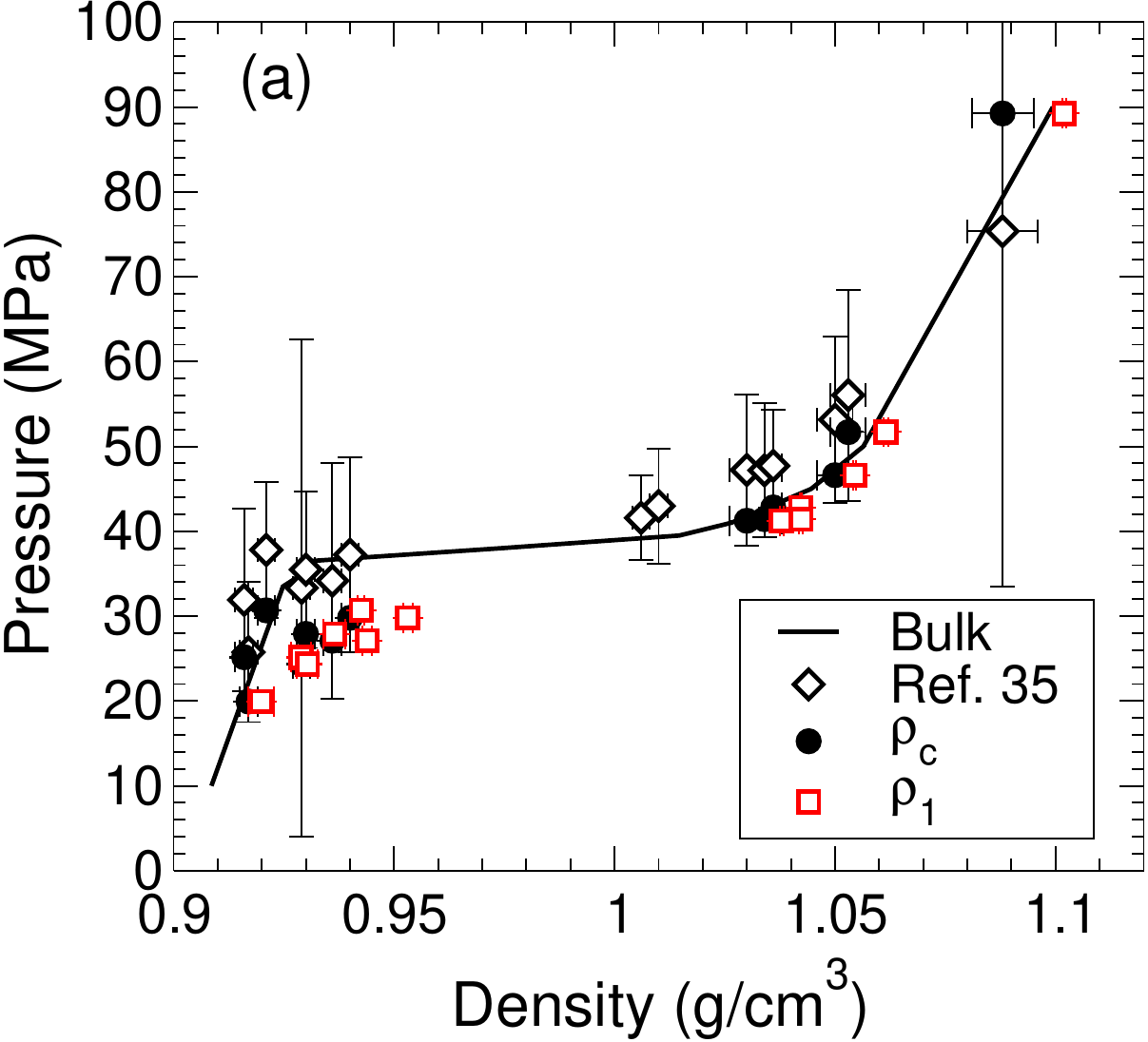}
\includegraphics[width=0.9\columnwidth]{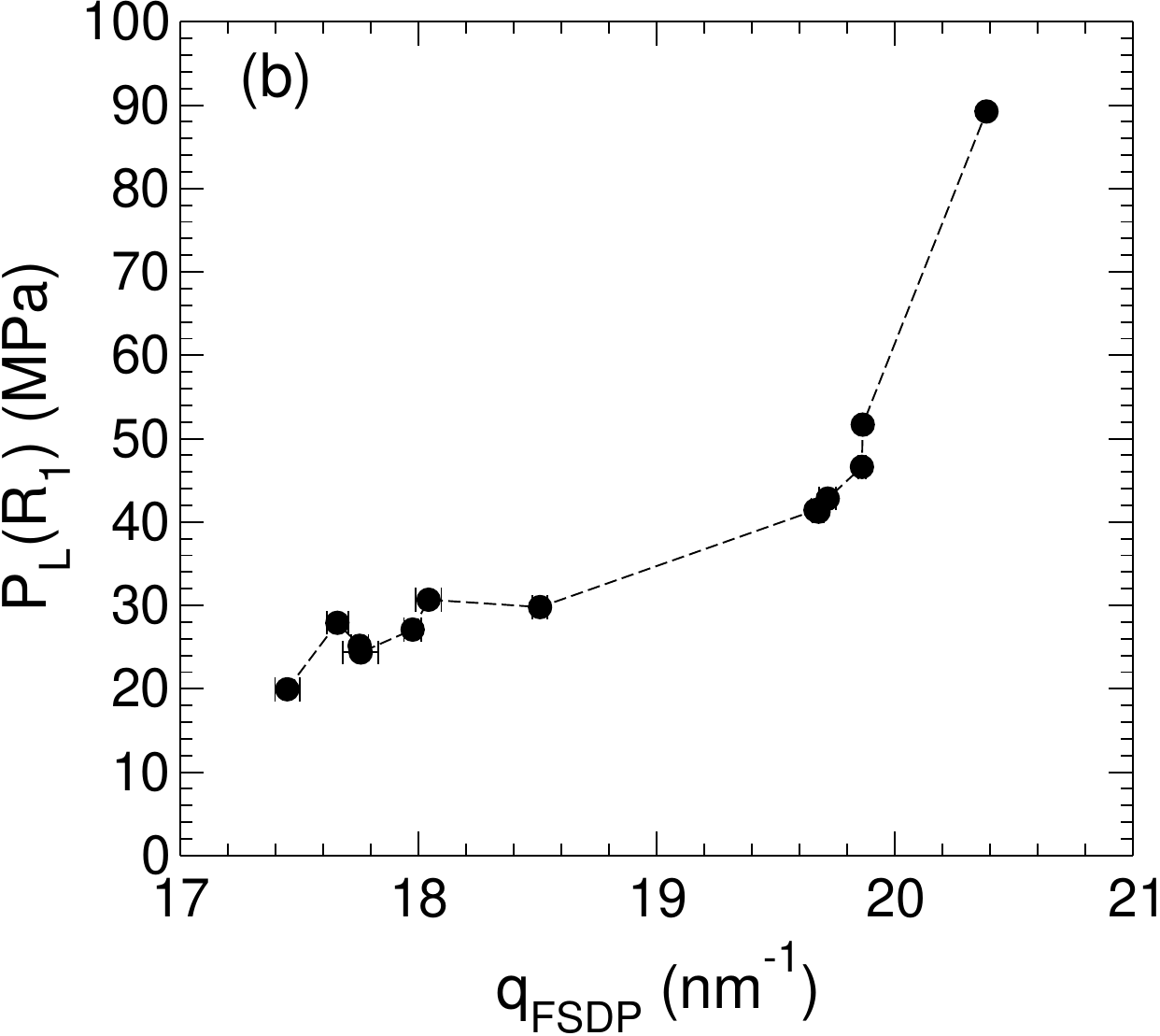}
\caption{Compare with Fig.~\ref{fig:PL_WAIL}. Laplace pressure for the WAIL model at 210~K. Panel (a) shows $P_L(R_1)$ as a function of $\rho_c$ (circles) and $\rho_1$ (squares), $P_L$ as a function of $\rho_c$ from Ref.~\cite{Malek2025PRL}, and the bulk result for $P$ as a function of $\rho$ (solid line). Panel (b) shows $P_L(R_1)$ as a function of $q_{\scriptscriptstyle\mathrm{FSDP}}$ (with symbols connected by dashed line segments).
We emphasize that the quantities $P_L(R_1)$, $\rho_1$, and $q_{\scriptscriptstyle\mathrm{FSDP}}$ are obtained from the $I(q)$ of nanodroplets.
%\red{[Check a version of Fig. 8a that includes P from the PRL.]}
}
\label{fig:appendix8}
\end{figure}

\bibliography{references}

\end{document}